\documentclass[preprint,12pt,nopreprintline]{elsarticle}
\usepackage[utf8]{inputenc}
\usepackage[T1]{fontenc}
\usepackage{graphicx}
\usepackage{amsmath,amssymb}
\usepackage{booktabs,longtable}
\usepackage[colorlinks=true,allcolors=blue]{hyperref}
\usepackage{xcolor,iftex}
\definecolor{contactlink}{RGB}{32,77,116}
\newcommand{\FrontmatterFont}[1]{\normalfont\fontsize{#1bp}{11bp}\selectfont}
\newcommand{\FrontmatterLStroke}{\l{}}
\newcommand{\FrontmatterSAcute}{\'S}
\newcommand{\FrontmatterEAcute}{\'e}
\newcommand{\NoteSize}{9.5}
\ifXeTeX
  \newcommand{\SetFrontmatterFont}[1]{%
    \renewcommand{\FrontmatterFont}[1]{%
      \font\frontmatterface="#1:-kern;-liga" at ##1bp\relax
      \frontmatterface
    }%
    \renewcommand{\FrontmatterLStroke}{ł}%
    \renewcommand{\FrontmatterSAcute}{Ś}%
    \renewcommand{\FrontmatterEAcute}{é}%
    \renewcommand{\NoteSize}{10}%
  }
  \IfFileExists{TimesNewRoman.ttf}
    {\SetFrontmatterFont{[TimesNewRoman.ttf]}}
    {\IfFileExists{texgyretermes-regular.otf}
       {\SetFrontmatterFont{[texgyretermes-regular.otf]}}
       {}}
\fi
\newcommand{\JSampleN}{65,646}
\newcommand{\JCalN}{8,209}
\newcommand{\JEligibleN}{65,134}
\newcommand{\JStreamN}{45}
\newcommand{\JCashYears}{20}
\newcommand{\JAnnualLossLow}{-47.03\%}
\newcommand{\JAnnualLossHigh}{-6.84\%}
\newcommand{\JHoneLossLow}{-48.09\%}
\newcommand{\JHoneLossHigh}{-2.29\%}

\newcommand{\JTirexAnnual}{-7.42\%}

\newcommand{\JMomentumReturn}{-38.60\%}
\newcommand{\JReversalReturn}{-4.06\%}
\newcommand{\JContextmeanReturn}{-62.99\%}

\newcommand{\JPassiveReturn}{918.57\%}

\newcommand{\JanName}{Jan Wo\FrontmatterLStroke{}yniak}
\newcommand{\RobertName}{Robert \FrontmatterSAcute{}lepaczuk}
\newcommand{\JanEmail}{j.wolyniak@student.uw.edu.pl}
\newcommand{\RobertEmail}{r.slepaczuk@uw.edu.pl}
\newcommand{\JanOrcid}{0009-0001-6186-3438}
\newcommand{\RobertOrcid}{0000-0001-5227-2014}

\newcommand{\AffiliationMark}[1]{%
  \raisebox{4bp}{\FrontmatterFont{8}#1}%
}
\newcommand{\AuthorLine}{%
  {\FrontmatterFont{12}%
  \JanName\AffiliationMark{a*},\space\space
  \RobertName\AffiliationMark{a}}%
}

\newcommand{\ContactLink}[2]{%
  \begingroup\hypersetup{urlcolor=contactlink}\href{#1}{#2}\endgroup
}
\newcommand{\ContactRow}[3]{%
  #1\hspace{7.125bp}\ContactLink{mailto:#2}{#2}%
  \hspace{9.5bp}\textbar\hspace{9.5bp}ORCID\space
  \ContactLink{https://orcid.org/#3}{#3}%
}
\newcommand{\FirstPageFootnotes}{%
  \put(110.8543bp,-642bp){\FrontmatterFont{\NoteSize}%
    We thank everyone we discussed this work with at the 2026 International Symposium on}%
  \put(110.8543bp,-653bp){\FrontmatterFont{\NoteSize}%
    Forecasting (ISF) in Montr\FrontmatterEAcute{}al for their feedback and suggestions. \JanName{} received the}%
  \put(110.8543bp,-664bp){\FrontmatterFont{\NoteSize}%
    Best Student Presentation Award for presenting the results of this study at the symposium.}%
  \put(110.8543bp,-671.175bp){\rule{52.1457bp}{0.35bp}}%
  \put(110.8543bp,-684bp){\FrontmatterFont{9.5}%
    * Corresponding author}%
  \put(110.8543bp,-697bp){\FrontmatterFont{9.5}%
    \ContactRow{\JanName*}{\JanEmail}{\JanOrcid}}%
  \put(110.8543bp,-711bp){\FrontmatterFont{9.5}%
    \ContactRow{\RobertName}{\RobertEmail}{\RobertOrcid}}%
}
\begin{document}
\begin{frontmatter}
\title{From Forecast Error to Trading Outcomes:\\A Chronological Decision-Layer Evaluation of Frozen Models in Hourly Bitcoin}
\author[uw]{Jan Wo\l{}yniak}
\author[uw]{Robert \'Slepaczuk}
\let\OriginalElsAuthors\elsauthors
\renewcommand{\elsauthors}{%
  \setbox0=\hbox{\OriginalElsAuthors}%
  \raisebox{0pt}[\ht0][\dp0]{\AuthorLine}%
}
\AddToHookNext{shipout/foreground}{\FirstPageFootnotes}
\address[uw]{University of Warsaw, Faculty of Economic Sciences, Department of Quantitative Finance and Machine Learning, Quantitative Finance Research Group, D\l{}uga 44/50, 00-241 Warsaw, Poland}
\begin{abstract}
We evaluate \JStreamN{} frozen forecast streams from seven families through a chronological decision layer with abstention, $IR^*$ threshold adaptation and annual configuration selection. We use 2017 calibration histories and \JSampleN{} common return intervals in 2018--2025, execute at one-minute-delayed opens and charge actual exposure changes.

We find higher H1 mean absolute error than origin-price persistence for every family. At ten basis points per exposure-unit change, all seven annual-selected procedures lose net capital, with cumulative returns between \JAnnualLossLow{} and \JAnnualLossHigh{}; every common H1 procedure also loses. Fully invested buy-and-hold BTC returns \JPassiveReturn{} on the same marks, while model procedures hold sparse exposures. Under the same selector, reversal loses less than every annual-selected model account and six of seven common H1 accounts; cash outperforms all of them. Large forecast deviations often oppose preceding price changes, but their subsequent returns and tail sample sizes differ substantially. We replay H1 threshold selection and switching costs in block resampling; every reference simultaneous interval against buy-and-hold or active controls includes zero.
\end{abstract}
\end{frontmatter}

\section{Introduction}
A financial forecast must pass through a decision rule before it can change wealth. That rule determines whether to act, how much exposure to take, how frequently to change it and which costs to incur. The distinction between statistical and economic forecast evaluation is established in the forecasting literature \cite{granger2000economic}. We ask how pretrained time-series forecasts behave under a specified decision rule and whether past outcomes identify configurations that perform well subsequently.

Time-series foundation models offer a useful setting for studying this question. Chronos and TimesFM apply reusable pretrained forecasting systems to new contexts \cite{ansari2024chronos,das2023timesfm}. Moirai and Chronos-2 broaden the input and forecasting design \cite{woo2024moirai,ansari2025chronos2}, while TiRex, TOTO and Tiny Time Mixers extend the architecture and application range \cite{auer2025tirex,cohen2025toto,ekambaram2024ttm}. We freeze forecasting weights and retain their output streams while calibrating trading thresholds and configurations from historical financial outcomes.

Hourly Bitcoin makes this separation economically consequential. Continuous trading produces many forecast origins, but a no-trade band can concentrate actual exposure into very few events. A generic price-error metric weights the full forecast sample; a selective account may depend on a handful of large movements. At the same time, threshold calibration can respond to transaction charges, so a cost experiment that reselects positions measures a different object from repricing an unchanged account. Heavy-tailed returns and temporal dependence make sparse outcomes particularly difficult to interpret \cite{cont2001empirical}.

We evaluate seven frozen forecasting pipelines within a shared long--short--flat framework. We include cash, rank threshold accounts by their preceding information ratios, and charge the selected account for its actual transitions. We allow processing time between observing the forecast-origin close and execution, and choose configurations before each test year from completed prior outcomes. We compare all pipelines on common origins using active controls, delayed-mark sensitivities and full risk measures.

We address three questions. First, how do H1 forecast accuracy and decision-relevant tail behavior compare across frozen streams and simple controls? Second, what financial outcomes follow when threshold and configuration choices respect chronological information and can select cash? Third, how do execution timing, memory and transaction charges affect the complete adaptive procedure, and which effects arise purely from accounting? We connect forecast tails to sparse activation, evaluate their selection from completed prior outcomes, and separate mechanical fee erosion from cost-induced changes in later decisions. We assess this mapping with H1 threshold-replay uncertainty and matched active controls. In Section~\ref{j:tsfmlab}, we present TSFM Lab as a reusable software extension for new models, datasets and applications.

We find net losses for all seven annual-selected procedures and all seven common H1 procedures under the primary specification. Buy-and-hold earns \JPassiveReturn{} with continuous exposure; model outcomes depend on much sparser decisions, including only seven completed episodes for annual-selected Chronos and one for TOTO. Recalibrated outcomes vary substantially with costs and selection histories, although higher charges cannot improve wealth on an unchanged exposure path. These findings identify two obstacles to interpreting an attractive configuration: limited evidence at the dates that trigger action, and policy changes when costs change. We report the full family panel and sensitivities, including positive alternatives. Our retrospective comparisons characterize the complete procedures; isolating individual design effects and testing a protocol fixed in advance require separate evaluations.

\section{Related literature and contribution}
General forecasting benchmarks provide standardized tests of transfer across tasks. GIFT-Eval combines point and probabilistic criteria across domains \cite{aksu2024gifteval}, while fev-bench makes task definitions, covariate availability and splitting explicit \cite{shchur2025fevbench}. FinVerse combines financial prediction, cross-sectional ranking and portfolio criteria, finding only moderate agreement between generic and financial benchmark rankings \cite{lee2026finverse}. It uses equal-weight long-only top-decile portfolios and longer holding horizons. We instead study hourly signed exposure on one asset, examining how abstention, temporal configuration selection and turnover affect financial outcomes.

Rahimikia et al. compare zero-shot inference, fine-tuning and finance-specific pretraining on daily financial excess returns \cite{rahimikia2025revisiting}. They find weak off-the-shelf zero-shot performance and improvements from finance-specific pretraining; their transaction-cost experiment uses models trained from scratch on financial data. Noguer i Alonso and Franklin likewise find that strong pretrained-model rankings on equity-return tasks coexist with small and sparse gains over random-walk forecasts \cite{noguer2026pretrained}. We complement these prediction and portfolio comparisons by holding archived forecasts fixed and evaluating their decision layer.

Meyer et al. distinguish direct train--test sample overlap from temporal overlap between correlated series in TSFM benchmarking \cite{meyer2026leakage}. We condition our analysis on archived forecast outputs; overlap between model pretraining and our evaluation record remains unverified.

Bysik and \'Slepaczuk evaluate XGBoost, LSTM and iTransformer on hourly Bitcoin under walk-forward forecasting and cost-aware execution, finding that naive gross gains can fail after ten-basis-point costs \cite{bysik2026costs}. Mroziewicz and \'Slepaczuk investigate temporal strategy-parameter optimization and transfer across cryptocurrency markets \cite{mroziewicz2026walkforward}. We extend this forecast-to-trade analysis to frozen streams with chronological hourly abstention and annual configuration choice, measuring how costs feed back into later selection.

White's reality check and Hansen's superior predictive ability framework formalize comparisons among searched financial alternatives \cite{white2000reality,hansen2005spa}. Multiple-testing and backtest-selection research also cautions against treating a historical maximum as a performance estimate \cite{harvey2016multiple,bailey2014deflated}. We evaluate chronological procedures with cash available and report every family. For uncertainty, we replay H1 threshold selection and separately resample realized annual-policy returns.

We combine three elements on the same frozen forecast streams: delayed execution with explicit calibration-return availability; adaptive and fixed rules with simple signals and activation-matched controls; and separate measurement of fixed-path fee erosion and cost-aware recalibration. This joint evaluation relates financial outcomes to the forecast stream, activation rule, selection history and cost specification.

\section{Data and evaluation design}
\label{j:design}

\subsection{Frozen forecasts and the information set}
We use hourly Bitstamp BTC/USD spot prices constructed from a minute archive downloaded from Bitstamp's official website on 22 July 2025 containing 7,127,731 records from 1 January 2012, 10:01 UTC to 22 July 2025, 00:51 UTC. Of these, 4,497,452 fall in 2017--2025; the archive extends beyond the study period. We evaluate archived forecasts from seven families: Chronos, Chronos-2, Moirai, TimesFM, TiRex, TOTO and Tiny Time Mixers (TTM), holding all forecasting weights fixed. A 512-observation context produces an $H$-step price forecast, with the completed horizon grid $H\in\{1,3,5,20,40\}$. TiRex contributes H1 and Chronos-2 alone contributes H40. Chronos-2 and TOTO use past BTC OHLCV channels; the other streams use closes. We therefore compare implemented forecasting pipelines. Table~\ref{j:roster} gives their identities and settings.

Table~\ref{j:coverage} summarizes the archive and sample coverage. The initial price sample contains 8,760 hourly source bars in 2017; the main sample contains 66,199 bars from January 2018 through July 2025. We require a separate 512-row context in each split and intersect all horizons' forecast-origin sets before financial evaluation. This gives \JCalN{} calibration return intervals and \JSampleN{} main intervals, with primary execution marks from 22 January 2018, 08:01 UTC to 20 July 2025, 10:01 UTC. We use these intervals for every primary financial account and the common context-eligible subset for forecast diagnostics. All horizons therefore face the same market opportunities and terminal conditions.

We construct hourly OHLCV bars using first open, maximum high, minimum low, last close and summed volume, with UTC bar-start timestamps. A bar's final OHLCV information enters the context only after its hour ends. Before allowing a new signal, we require the preceding 512 bars to be consecutive calendar hours with 60 observed minute records each. This uses coverage known at the decision time and disables signals during the 512-row context recovery following the March 2025 interruption. The minute archive jumps from 15 March 2025, 00:00 UTC to 19:21 UTC, leaving 1,160 consecutive minute timestamps absent. The first eligible origin after the interruption is the 6 April 2025 03:00 UTC bar, with execution at 04:01. The hourly grid has 18 entirely absent bars, with UTC labels 15 March 2025, 01:00--18:00; the 00:00 and 19:00 bars contain one and 39 minute records, respectively. The final 22 July 2025, 00:00 bar contains 52 records because the archive ends at 00:51. We do not interpolate prices during our processing. The archive includes zero-volume, unchanged-price minutes (42,338 in 2017 and 106,517 in the main sample); they were supplied in the downloaded archive, but their upstream construction is not established, and their presence does not establish executable quotes. In the main panel, \JEligibleN{} origins satisfy this condition.

We did not fine-tune the forecasting systems on the local trading task. Frozen weights do not establish absence of the historical observations from pretraining. We exclude MOMENT-1-small because its archived forecasts used full-split normalization, which incorporates future information. Lag-Llama is excluded because hardware and runtime constraints prevented a comparable full-sample run and matching 2017 calibration. We replay the archived prediction files without regenerating forecasts. Our analysis conditions on these outputs and does not estimate forecast-generation uncertainty or pretraining membership.

\begin{table}[htbp]
\centering\footnotesize
\caption{Observed minute records and derived hourly-bar coverage. Hours are UTC, labelled by bar start; the main period ends at the archive cutoff, 22 July 2025 00:51 UTC. An hourly bar is complete when all 60 minute timestamps are present. The first and last archive hours are partial because they straddle the archive endpoints. These counts measure records, not trading activity or quote availability. Source: retained Bitstamp BTC/USD minute archive.}
\label{j:coverage}
\setlength{\tabcolsep}{3pt}
\begin{tabular}{@{}lrrrrrr@{}}
\toprule
Period & Minute records & Clock hours & Present & Complete & Partial & Missing \\
\midrule
Full archive & 7,127,731 & 118,815 & 118,797 & 118,793 & 4 & 18 \\
2017 calibration & 525,600 & 8,760 & 8,760 & 8,760 & 0 & 0 \\
2018--July 2025 & 3,971,852 & 66,217 & 66,199 & 66,196 & 3 & 18 \\
\bottomrule
\end{tabular}
\end{table}

\subsection{From forecast to delayed exposure}
Let $b$ denote the last completed context bar, with close $P_b$. Its saved predictions are $\widehat P_{b+h\mid b}$. The two supported reductions are
\begin{equation}
 A_b^{\mathrm{first}}=\widehat P_{b+1\mid b},\qquad
 A_b^{\mathrm{mean}}=H^{-1}\sum_{h=1}^{H}\widehat P_{b+h\mid b}.
\end{equation}
H1 has only one distinct reduction. Across the seven families the retained grid contains \JStreamN{} horizon--reduction streams. The implied relative edge and threshold exposure are
\begin{equation}
 e_b=A_b/P_b-1,\qquad
 p_b(\tau)=\begin{cases}1&e_b>\tau,\\-1&e_b<-\tau,\\0&|e_b|\leq\tau.\end{cases}
\label{j:signal}
\end{equation}
A horizon-mean forecast changes the signal; it does not impose an $H$-hour holding period. Positions can change at every subsequent eligible decision.

We use the minute-bar open exactly one minute after the context bar ends as the primary execution mark $Q_b$. A context ending with the bar labeled 07:00 becomes complete at 08:00, and the first execution proxy is the 08:01 minute open. The exposure earns the return to the next available scheduled mark,
\begin{equation}
 r_b^Q=Q_{b+1}/Q_b-1.
\end{equation}
This assumed processing allowance separates observing the origin close from execution; it does not measure inference latency, and minute opens do not record bid--ask fills. We test five- and 60-minute schedules for timing sensitivity. When a scheduled mark is missing, we retain the preceding exposure until the next available scheduled mark, bearing the full intervening price change. We allow new nonzero exposures after an interruption only when the context-coverage requirement is restored.

Let $p_{b-1}$ be the exposure entering the current execution mark, $E_b$ wealth and $c$ the proportional charge per exposure-unit change. The directional account evolves as
\begin{equation}
 E_{b+1}=E_b(1-c|p_b-p_{b-1}|)(1+p_b r_b^Q),\qquad p_{-1}=0.
\label{j:account}
\end{equation}
An entry or exit incurs one unit of turnover and a direct reversal two. We charge the selected account for its actual exposure changes, including changes caused by threshold or annual configuration selection, without deducting candidate-account fees a second time. We liquidate every account at its final mark and charge any resulting exit. Our primary financial benchmark is buy-and-hold BTC: it enters at the first execution mark, remains fully invested and liquidates at the same final mark, paying the same entry and exit charge. Cash is an available flat action.

We set the primary charge to $c=0.001$ (0.1\%, or ten basis points) per opening or closing exposure unit, following Bieganowski and \'Slepaczuk \cite{bieganowski2025autoencoder} and Mroziewicz and \'Slepaczuk \cite{mroziewicz2026walkforward}; both charge a reversal twice. We test a cost grid from zero to 30 basis points. These charges follow a literature convention and do not estimate a specific historical venue tariff. Our signed-exposure account omits historical borrowing, funding and market impact. We also recalculate long-or-flat policies to assess dependence on short exposure.

\subsection{Information-ratio threshold adaptation}
We choose thresholds from the same 21-band grid for every model and active control:
\begin{equation*}
\begin{split}
100\mathcal T={}&\{0.125,0.25,0.5,0.75,1,1.5,2,2.5,3,4,5,7,10\}\\
&{}\cup\{12.5,15,17.5,20,22.5,25,27.5,30\}.
\end{split}
\end{equation*}
Each band produces a counterfactual candidate account under Equation~\ref{j:account}. We follow the compounded-return information-ratio convention used by Bieganowski and \'Slepaczuk \cite{bieganowski2025autoencoder}. For the $n_b$ completed candidate net returns $R_s(\tau)$ in the available window $\mathcal H_b$, define
\begin{align}
 \mathrm{ARC}_b(\tau)&=\exp\!\left[\frac{Y}{n_b}\sum_{s\in\mathcal H_b}\log(1+R_s(\tau))\right]-1,\\
 \mathrm{ASD}_b(\tau)&=\sqrt{Y}\,s\{R_s(\tau):s\in\mathcal H_b\},\\
 S_b(\tau)=IR_b^*(\tau)&=\frac{\mathrm{ARC}_b(\tau)}{\mathrm{ASD}_b(\tau)},\qquad Y=8,765.82.
\label{j:irscore}
\end{align}
The sample standard deviation uses denominator $n_b-1$. This criterion balances compounded net growth against return variability. We test total-growth maximization separately as an objective sensitivity.

At decision $b$, $\mathcal H_b$ contains at most $W=8,760$ preceding candidate-return rows whose execution-return endpoint is available before the signal decision. For one- and five-minute marks, we exclude both the current return and the preceding return ending at the current future execution mark. For the 60-minute stress, we conservatively exclude one further row. All calibration outcomes precede the first main decision. We select
\begin{equation}
 a_b=\mathop{\arg\max}_{a\in\{\mathrm{cash}\}\cup\mathcal T} S_b(a),
 \quad S_b(\mathrm{cash})=0.
\label{j:selection}
\end{equation}
We admit only finite ratios with positive historical growth to displace cash. Cash wins a zero tie; the largest band wins a positive numerical tie. We choose cash with fewer than 24 completed return rows or zero/undefined candidate volatility. Those rows include flat observations: we impose no minimum number of active trades. This retains IR as the optimization criterion without selecting a loss-making candidate when all risky alternatives have negative scores. We report negative realized information ratios in full.

We initialize candidate histories from the matching 2017 forecasts. Calibration and main candidate accounts each begin flat, with no return across the split. The main panel begins with \JCalN{} historical return rows, so the nominal one-year window is initially shorter. We count retained execution intervals for the history and use elapsed timestamps for annualized wealth and drawdown duration. We test six-month and two-year threshold windows.

\subsection{Chronological configuration selection}
We report two complementary panels. The \emph{common H1 panel} fixes first-lead H1 forecasts and Equation~\ref{j:selection} for every family. It isolates the forecast streams under one shared decision procedure. The \emph{annual-selection panel} permits the available horizons and reductions, but chooses a stream before each calendar year using only its preceding adaptive-account results.

At each 1 January boundary, we compare flat exposure with every family horizon--reduction stream over the preceding 24 calendar months, using only intervals completed strictly before the boundary. We score each stream's completed adaptive-account returns by $IR^*$ with the hourly selector's annualization convention. We select the largest finite positive ratio; otherwise the family stays flat for that year. The 2018 choice uses the available 2017 calibration outcomes. We assign configurations by the completed context bar's origin year: under the primary schedule, the first bar labeled 1 January executes at 01:01 UTC, while the 00:01 execution still uses the preceding year's configuration. Selected streams continue to adapt thresholds within the year; the annual configuration remains fixed. We test twelve- and 36-month outer histories separately.

We run each annual-selection account continuously across year boundaries, charging stream changes according to their resulting exposure changes. Table~\ref{j:folds} reports all 56 family--year choices and their last available training endpoints. Our protocol is retrospective and was specified after inspecting the historical sample; it provides causally ordered choices, not an untouched holdout. We report every family and obtain headline returns from these chronological procedures.

\subsection{Active controls and mechanism diagnostics}
We report buy-and-hold return, risk and information ratios alongside the model procedures. Our active diagnostic signals are the last observed hourly return (momentum), its negative (reversal), and the 512-close context mean relative to the current close. We apply the same threshold grid, $IR^*$ rule, calibration history, execution marks and charges to these signals. Persistence supplies the next-price forecast-error baseline and a flat financial control. We compare models with buy-and-hold using capital growth and risk-adjusted measures together, since exposures differ substantially.

We use two controls to separate forecast direction from sparse activation. First, we replace direction on the model procedure's active rows with the opposite sign of the preceding hourly return, retaining the model's direction after a zero change. We recalculate this matched-activation reversal control's switching costs; matched activity can still produce different turnover. Second, we reprice 499 distant circular shifts of each annual-selected position pattern, including boundary fees. These shifts preserve active share and circular holding geometry while changing alignment with market returns. We interpret them as conditional timing placebos.

We also test dependence on the decision rule. For each model's annual and H1 account, we construct an activation-matched long control by replacing every nonzero position with $+1$, retaining cash on the original inactive rows and charging its own actual turnover. For the seven H1 model streams and the three simple active signals, we apply two fixed rules: $p_b=\operatorname{sign}(e_b)$ when $|e_b|>h_b$, and zero otherwise. The fee-linked rule uses $h_b=2c=0.002$; the volatility rule uses $h_b=\max(2c,\sigma_b)$, where $\sigma_b$ is the sample standard deviation of the 511 close-to-close returns within the completed 512-close context. We retain the original context eligibility, execution marks and charges. The $2c$ hurdle represents the nominal entry-plus-exit charge; execution-price changes can still prevent a forecast of that size from breaking even. We specify these retrospective diagnostics without optimizing the hurdles over their outcomes and report every case separately from the primary adaptive procedures.

We compare each H1 absolute-error series with persistence using two-sided Diebold--Mariano statistics \cite{diebold1995, newey1987}. Bartlett HAC standard errors use 24 hourly lags on the full hourly grid with missing or ineligible slots contributing zero weight; we adjust the seven model comparisons by Holm's procedure. A 168-lag sensitivity preserves the qualitative conclusions. We relate absolute H1 edge bands to subsequent signed execution returns and preceding signed price changes, fixing the bands at 0.125\%, 0.5\%, 1\% and 2\% without profit optimization. We also report directional accuracy on activated observations, active-row counts, correlation between edges and preceding returns, and exposure-episode concentration. These descriptive associations distinguish average forecasting skill, economically relevant tails and simple reversal behavior.

\subsection{Performance and uncertainty}
Continuous table entries are rounded to two decimal places; counts, years and dates retain their integer or calendar representation. A displayed 0.00 can represent a small nonzero value, and p-values that would round to zero are shown as $<0.01$. All calculations use unrounded quantities.

We report cumulative net return, annualized compounded return (ARC), annualized sample standard deviation (ASD), $IR^*$, its drawdown-adjusted extension $IR^{**}$, positive-loss maximum drawdown and maximum time below the running high-water mark. The information-ratio definitions follow Bieganowski and \'Slepaczuk \cite{bieganowski2025autoencoder}; the drawdown-aware convention is also used by Mroziewicz and \'Slepaczuk \cite{mroziewicz2026walkforward}. For $N$ net account returns $R_b=E_{b+1}/E_b-1$, elapsed years $T$, sample standard deviation $s_R$ and predominant hourly frequency $Y=8,765.82$,
\begin{align}
G&=E_N/E_0-1,&\mathrm{ARC}&=(E_N/E_0)^{1/T}-1,\\
\mathrm{ASD}&=\sqrt{Y}s_R,&IR^*&=\mathrm{ARC}/\mathrm{ASD},\\
IR^{**}&=\frac{\operatorname{sign}(\mathrm{ARC})\,\mathrm{ARC}^2}{\mathrm{ASD}\,\mathrm{MDD}},\\
IR^{***}&=\frac{\mathrm{ARC}^3}{\mathrm{ASD}\,\mathrm{MDD}\,\mathrm{MLD}},\\
\mathrm{MDD}&=\max_b\left(1-\frac{E_b}{\max_{u\leq b}E_u}\right).
\end{align}
The asterisk distinguishes the cited compounded-return ratio from a conventional benchmark-relative active information ratio. We also report the latter against net buy-and-hold:
\begin{equation}
 IR_{\mathrm{BTC}}=\sqrt{Y}\,
 \frac{\overline{R-R^{\mathrm{BH}}}}{s(R-R^{\mathrm{BH}})}.
\end{equation}
Both series use identical execution intervals and charges; buy-and-hold compared with itself has zero tracking error and an undefined active ratio. This separates absolute risk efficiency ($IR^*$ and $IR^{**}$) from performance per unit of tracking risk ($IR_{\mathrm{BTC}}$). The conventional zero-cash-rate Sharpe ratio remains a supplementary statistic.

We measure maximum underwater duration (MLD) in elapsed years, including unresolved terminal declines, and use elapsed timestamps for both ARC and duration. The $IR^{***}$ diagnostic uses fractional ARC, ASD and MDD and is undefined for zero denominators; it is not a selection objective in this study. Every path includes initial wealth and terminal liquidation. We leave flat-path risk ratios undefined and reconcile episode returns and log contributions with the complete capital account. \ref{j:additional} gives full risk, activity and concentration diagnostics.

For the annual-selection paths, we draw paired year-stratified circular blocks of realized net-log-return differences against net buy-and-hold and the three active diagnostic controls, retaining the realized annual configuration choices. All 28 contrasts share sampled indices and a simultaneous maximum-statistic band. We also replay the complete \emph{H1 threshold decision layer} inside the bootstrap: we jointly resample archived edges and execution returns, including the 2017 calibration record, and recalculate $IR^*$ scores, flat decisions, positions, switching charges and terminal liquidation in every replicate. We recalculate buy-and-hold on each sampled return history with entry and exit charges. The H1 reference uses 799 replicates and 168-row blocks, with 24- and 720-row sensitivities; the separate annual-path reference uses 1,000 replicates. We report the fixed-rule and matched-long panels as descriptive comparisons without significance tests.

For contrast $j$, let $\widehat\theta_j$ be the annualized mean log-return difference and $d_{mj}=\widehat\theta^*_{mj}-\widehat\theta_j$ its replay deviation. With bootstrap standard deviation $s_j$, the reference simultaneous envelope is
\begin{equation}
 \widehat\theta_j\ \pm\ q_{0.95}\!\left(\max_j |d_{mj}/s_j|\right)s_j.
\end{equation}
The common indices preserve model--control pairing and within-block dependence \cite{kunsch1989bootstrap}. We keep calendar-year lengths and calibration/main membership fixed. The envelopes therefore condition on the archived forecast--return record and exclude uncertainty in forecast generation, pretraining and future market regimes. H1 replay and annual-path inference retain their distinct scopes; we interpret observed losses, uncertain differences and policy sensitivities separately.

\section{Results}
\label{j:results}

\subsection{Forecast quality and decision-relevant tails}
We compare H1 forecasts on the common eligible origins in Table~\ref{j:forecast}. Every family has higher mean absolute error than persistence, both in price units and after division by the known origin close; persistence's relative MAE is 43.10 basis points. Directional accuracy is close to one half. The different rankings by price error, direction and financial performance reflect the distinct targets of typical forecast accuracy and selective trading.

\begin{table}[htbp]
\centering\footnotesize
\caption{H1 forecast diagnostics on the 65,134 common eligible contexts. MAE is in USD; relative MAE divides each error by its known origin close and is in basis points. Direction is exact next-close sign accuracy in percent. $\rho(e,r_{-1})$ is the Pearson correlation of implied forecast return and the preceding observed close return. Persistence predicts the current close. Source: archived model diagnostics and persistence on matching eligible origins.}
\label{j:forecast}
\setlength{\tabcolsep}{4pt}
\begin{tabular}{@{}lrrrr@{}}
\toprule
Predictor & MAE (USD) & Relative MAE (bp) & Direction & $\rho(e,r_{-1})$ \\
\midrule
Chronos & 151.93 & 48.30 & 49.85 & -0.02 \\
Chronos-2 & 144.14 & 46.36 & 50.62 & -0.32 \\
Moirai & 184.62 & 62.31 & 50.24 & -0.08 \\
TimesFM & 137.97 & 43.91 & 51.29 & -0.30 \\
TiRex & 137.51 & 43.92 & 50.74 & -0.08 \\
TOTO & 138.62 & 44.09 & 51.04 & -0.20 \\
TTM & 161.05 & 52.37 & 50.48 & -0.20 \\
Persistence & 135.31 & 43.10 & -- & -- \\
\bottomrule
\end{tabular}
\end{table}

The mean absolute-error differences relative to persistence are positive for every family. Table~\ref{j:forecast-dm} reports two-sided HAC tests, with Holm-adjusted $p<0.001$ for all seven comparisons. These tests condition on the archived streams and do not establish transfer to a new period. The context-mean control has correlation $-0.075$ between its edge and the preceding return, illustrating that such a negative association can arise mechanically.
\begin{table}[htbp]
\centering\footnotesize
\caption{H1 absolute-error comparisons against origin-price persistence on 65,134 common eligible contexts. $\Delta$MAE is model minus persistence in USD; positive values favor persistence. Two-sided Diebold--Mariano statistics use Bartlett HAC standard errors with 24 hourly lags; Holm adjustment covers the seven family comparisons. Missing or ineligible hours have zero weight on the full hourly grid. These asymptotic tests condition on the archived forecasts and are descriptive for this historical sample. Source: archived H1 forecasts and origin-price persistence comparisons, calculated by the forecast-uncertainty analysis.}
\label{j:forecast-dm}
\begin{tabular}{@{}lrrrr@{}}
\toprule
Family & $\Delta$MAE (USD) & HAC SE (USD) & $z$ & Holm $p$ \\
\midrule
Chronos & 16.62 & 0.48 & 34.68 & $<0.01$ \\
Chronos-2 & 8.82 & 0.37 & 23.63 & $<0.01$ \\
Moirai & 49.30 & 3.20 & 15.41 & $<0.01$ \\
TimesFM & 2.66 & 0.21 & 12.40 & $<0.01$ \\
TiRex & 2.19 & 0.18 & 12.46 & $<0.01$ \\
TOTO & 3.30 & 0.19 & 17.51 & $<0.01$ \\
TTM & 25.73 & 0.92 & 28.01 & $<0.01$ \\
\bottomrule
\end{tabular}
\end{table}

\begin{figure}[htbp]
\centering\includegraphics[width=\linewidth,height=0.74\textheight,keepaspectratio]{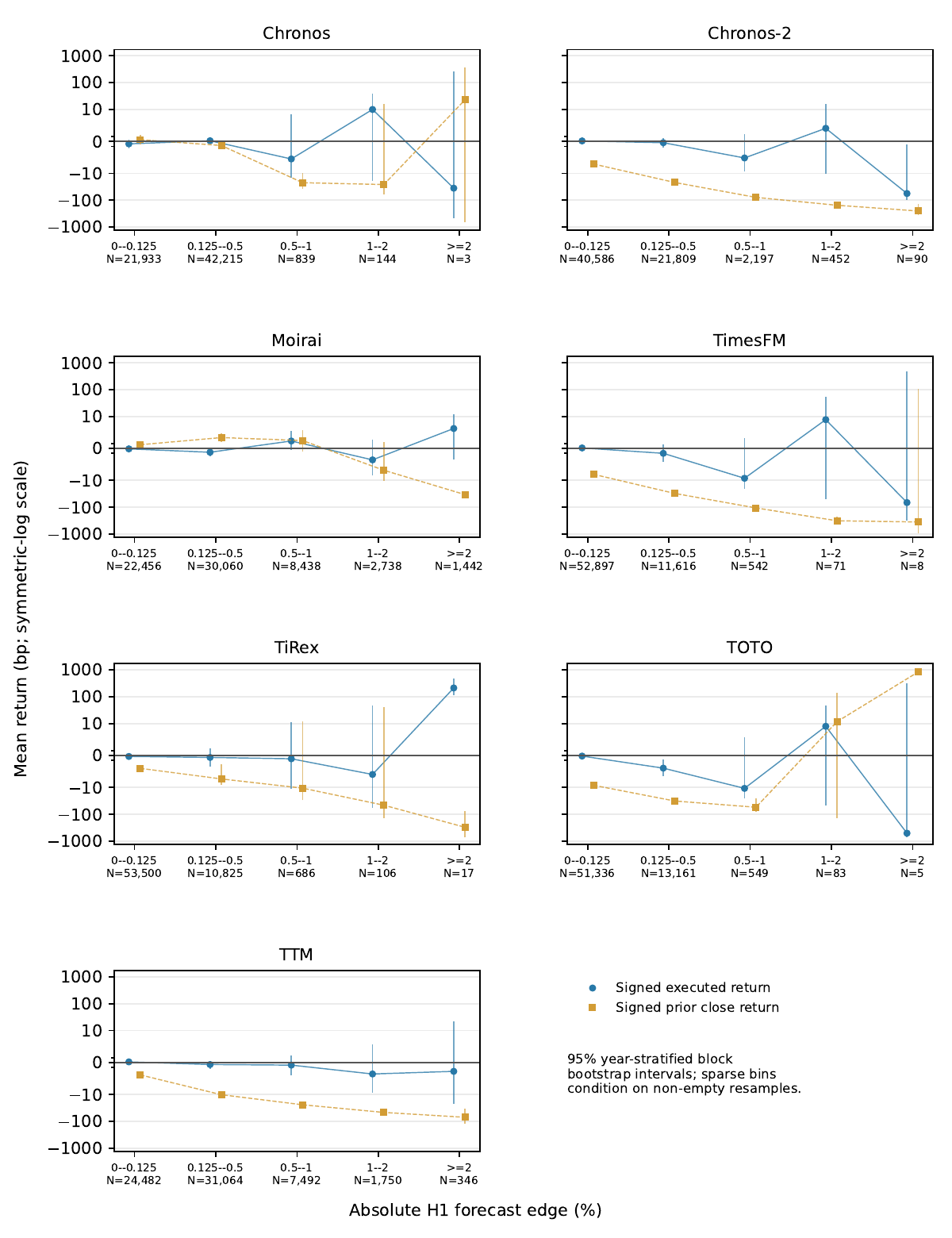}
\caption{Fixed-bin H1 edge diagnostics for all seven families. Blue marks show the mean subsequent executed return multiplied by forecast direction; gold marks show the preceding hourly return multiplied by that same direction. Counts below each bin are family-specific eligible observations. Vertical lines are pointwise 95\% percentile intervals from 2,000 year-stratified 168-hour circular-block bootstrap draws over the full hourly grid. Intervals condition on non-empty bin resamples; top bins for Chronos, TiRex and TOTO are non-empty in 1,896, 1,999 and 1,759 draws, respectively. The symmetric-log vertical scale is linear within $\pm5$ basis points; all panels share the scale. The intervals are unadjusted for multiple comparisons, descriptive and not tests of selected trading policies. Source: archived forecasts and minute-open execution replay.}
\label{j:edgefigure}
\end{figure}

We relate forecast edges to preceding price changes and subsequent execution returns in Figure~\ref{j:edgefigure}. Several streams become increasingly contrarian after large moves, with different subsequent outcomes. TiRex has 17 eligible H1 observations with an absolute implied edge above 2\%; their average sign-aligned subsequent return is about 211 basis points and their preceding sign-aligned move about $-304$ basis points. TTM has 346 observations in the same band, with an average subsequent sign-aligned return of about $-1.8$ basis points. Pointwise 95\% year-stratified 168-hour block-bootstrap intervals for TiRex's and TTM's top-bin subsequent means are approximately [117, 482] and [$-22$, 22] basis points, respectively. The intervals condition on non-empty resamples and are particularly unstable in sparse bins; they are exploratory and do not establish a reproducible predictive or trading effect.

We examine selected observations in Table~\ref{j:mechanism}. Direction, movement size and charges jointly determine capital growth: a hit rate above 50\% can coexist with losses when incorrect positions meet larger moves or gains fail to cover turnover. We assess these tail patterns through the chronological policies below.

\subsection{Chronological policies and active controls}
We evaluate every family under annual configuration selection and the common H1 rule (Table~\ref{j:performance}). At the primary one-minute execution allowance and ten-basis-point charge, all seven annual accounts lose capital, with cumulative returns from \JAnnualLossLow{} to \JAnnualLossHigh{}. All common H1 accounts also lose, ranging from \JHoneLossLow{} to \JHoneLossHigh{}. We obtain these results by selecting each action from completed prior outcomes.

\begin{table}[htbp]
\centering\footnotesize
\caption{IR-based annual configuration selection and the common H1 policy, with buy-and-hold as the principal financial comparator. All accounts use the same delayed minute-open marks, 0.1\% charge per exposure-unit change, initial entry and terminal liquidation. Net, ARC and positive-loss MDD are percentages; Active is the percent of held return rows. $IR^*=ARC/ASD$ and $IR^{**}=\operatorname{sign}(ARC)ARC^2/(ASD\,MDD)$ are unitless. H1 Net uses the common H1 IR-based threshold selector; the buy-and-hold path is identical in both panels. Entries in the $IR^{***}$ column are multiplied by 1,000 and use unrounded saved metrics and elapsed years. Continuous measures are rounded to two decimals; displayed 0.00 may represent a nonzero value after rounding. Source: frozen-forecast decision-layer replay.}
\label{j:performance}
\setlength{\tabcolsep}{3pt}
\begin{tabular}{@{}lrrrrrrrr@{}}
\toprule
Family & Net & ARC & $IR^*$ & $IR^{**}$ & $IR^{***}$ & MDD & Active & H1 Net \\
\midrule
Chronos & -12.88 & -1.82 & -0.45 & -0.06 & -0.15 & 13.28 & 0.01 & -10.11 \\
Chronos-2 & -47.03 & -8.13 & -0.91 & -0.16 & -1.70 & 47.45 & 0.22 & -48.09 \\
Moirai & -6.84 & -0.94 & -0.09 & 0.00 & -0.01 & 22.46 & 0.12 & -11.93 \\
TimesFM & -16.76 & -2.42 & -0.47 & -0.06 & -0.19 & 19.76 & 0.03 & -4.55 \\
TiRex & -7.42 & -1.02 & -0.12 & 0.00 & -0.01 & 26.43 & 0.06 & -16.52 \\
TOTO & -25.45 & -3.84 & -0.46 & -0.07 & -0.49 & 25.45 & 0.00 & -2.29 \\
TTM & -7.11 & -0.98 & -0.10 & 0.00 & 0.00 & 26.59 & 0.42 & -23.13 \\
BTC buy-and-hold & 918.57 & 36.32 & 0.52 & 0.25 & 38.71 & 77.22 & 100.00 & 918.57 \\
\bottomrule
\end{tabular}
\end{table}

\begin{figure}[htbp]
\centering\includegraphics[width=\linewidth]{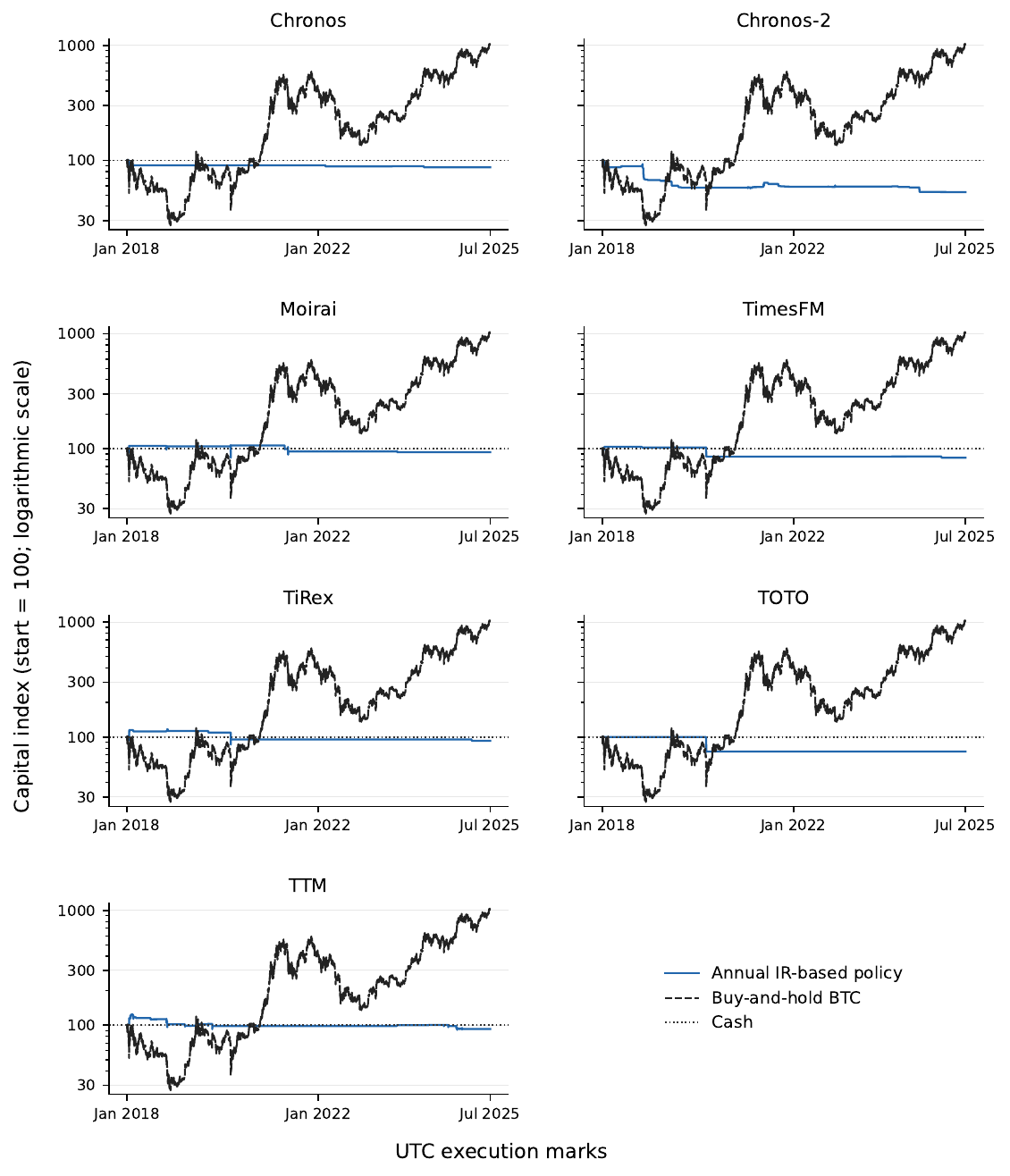}
\caption{All annual-selected family accounts under the primary one-minute execution schedule and ten-basis-point charge. Indexed capital begins at 100; logarithmic vertical scales and dates are common. Blue paths are model procedures, black dashed paths are buy-and-hold BTC, and dotted paths mark flat capital. Terminal liquidation is included. Source: frozen-forecast decision-layer replay.}
\label{j:pathfigure}
\end{figure}

Our annual selector chooses cash in \JCashYears{} of the 56 family--year decisions. The accounts are active on 0.003--0.416\% of return rows; Chronos contains seven completed exposure episodes and TOTO one. Trading evidence is therefore concentrated in a small set of events despite the \JSampleN{}-interval price panel. Among the 36 non-cash family--year choices, 10 have positive, eight zero and 18 negative subsequent calendar-period returns, averaging approximately $-3.6\%$. Using unrounded archived values, the Spearman rank correlation between training $IR^*$ and subsequent return is 0.069. A paired calendar-year cluster bootstrap (10,000 draws, resampling the eight years with all their non-cash family choices) gives a 95\% percentile interval of approximately $[-0.36,0.36]$. This descriptive interval is limited by the small number of years and is not evidence of selection skill. The nine choices with training $IR^*>0.8$ have four positive and five negative subsequent returns, averaging $-4.7\%$. The 24-return minimum includes flat account returns, rather than requiring 24 trades. Of the 36 non-cash choices, 12 have fewer than ten fully closed training-window episodes; the median is 14.5, with a range of 1--181. Median active rows are 25, with a range of 1--515. Selected bands span 16 distinct levels across families, including decision rows with zero resulting exposure. We show the capital paths against net buy-and-hold in Figure~\ref{j:pathfigure} and their calendar-period returns in Table~\ref{j:annual}.

We obtain losses for the active controls as well: \JMomentumReturn{} for momentum, \JReversalReturn{} for reversal and \JContextmeanReturn{} for context mean (Table~\ref{j:controls}). Reversal loses less than every annual-selected model account and six of seven common H1 accounts; cash outperforms all model accounts. These are descriptive comparisons, and the simultaneous intervals discussed below include zero. These controls use the same threshold selector; we examine alternative entry rules separately below. Buy-and-hold BTC earns \JPassiveReturn{} on matching execution marks. We report its $IR^*$ and $IR^{**}$ alongside the model accounts to compare both the opportunity cost of sparse participation and the difference in risk.

\begin{table}[htbp]
\centering\footnotesize
\caption{Matched financial controls. Momentum, reversal and context mean use the same hourly IR-based threshold selector, charge and delayed marks. Buy-and-hold BTC remains fully invested; cash is an additional abstention control. Returns, ARC, MDD and Active are percentages; turnover includes entry and terminal exit. Continuous measures are rounded to two decimals; displayed 0.00 may represent a nonzero value after rounding. Source: frozen-forecast decision-layer replay.}
\label{j:controls}
\setlength{\tabcolsep}{4pt}
\begin{tabular}{@{}lrrrrrr@{}}
\toprule
Control & Net & ARC & MDD & Active & Turnover & Episodes \\
\midrule
Buy-and-hold BTC & 918.57 & 36.32 & 77.22 & 100.00 & 2 & 1 \\
Momentum & -38.60 & -6.30 & 41.64 & 0.09 & 110 & 55 \\
Reversal & -4.06 & -0.55 & 14.69 & 0.11 & 134 & 67 \\
Context mean & -62.99 & -12.43 & 75.62 & 2.26 & 374 & 187 \\
Cash & 0.00 & 0.00 & 0.00 & 0.00 & 0 & 0 \\
\bottomrule
\end{tabular}
\end{table}

\subsection{Accounting costs and the response of the decision rule}
We separate the accounting effect of charges from their effect on later decisions. For any unchanged exposure vector, Equation~\ref{j:account} gives
\begin{equation}
 \frac{E_n(c)}{E_n(0)}=\prod_b(1-c|\Delta p_b|)\,(1-c|p_{n-1}|).
\label{j:feeidentity}
\end{equation}
The final factor liquidates any terminal exposure. Higher charges reduce wealth on a fixed path. In Table~\ref{j:fixedfees}, six primary exposure paths lose even when repriced at zero fees, so costs alone cannot explain their losses. TTM earns 6.0\% without fees; charges reverse its gain. Direction and activation therefore contribute alongside fee erosion. Positions remain those selected at the primary charge; the next comparison recalibrates them.

\begin{figure}[htbp]
\centering\includegraphics[width=\linewidth]{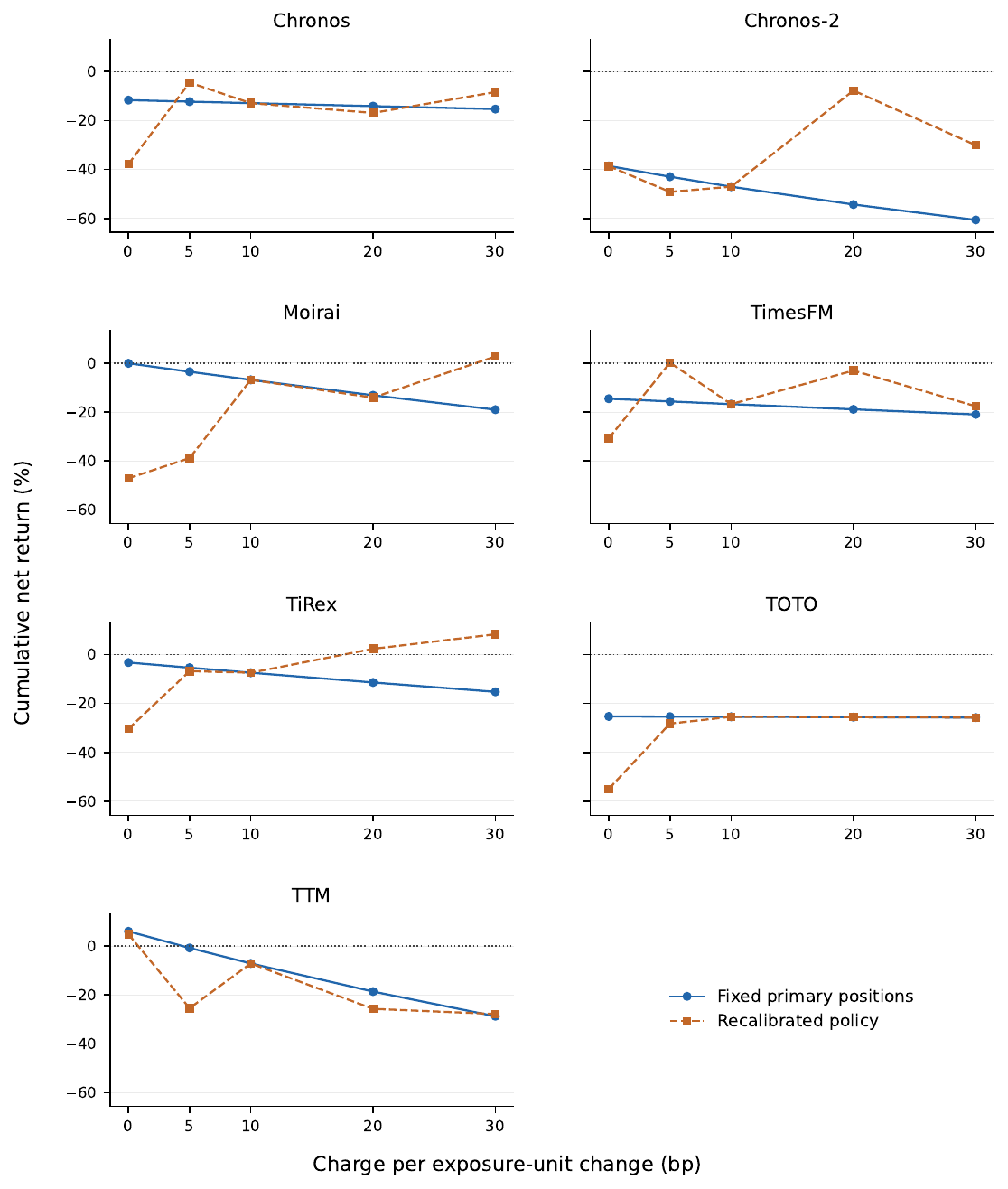}
\caption{Cost accounting and endogenous policy response. Blue curves reprice unchanged primary positions selected under a ten-basis-point charge; orange curves recalculate threshold histories and annual configuration choices under each charge. Both curves agree at ten basis points. Charges are basis points per position-unit change; vertical values are cumulative net returns in percent. Common scales include zero. Source: decision-layer replay and fixed-position repricing.}
\label{j:costfigure}
\end{figure}

We then recalculate candidate histories and decisions at each charge (Figure~\ref{j:costfigure}). Recalibrated outcomes vary with the assumed charge because exposures and configuration choices change. At zero fees, five of seven recalibrated family accounts lose more than at ten basis points; turnover for these recalibrated alternatives is not reported, so the mechanism cannot be identified from these results alone.

Comparing separately selected gross and net accounts combines fee erosion with policy selection. We report both components and retain ten basis points as the primary charge throughout.

\subsection{Execution, memory and direction controls}
We recalculate the complete procedures at alternative charges and execution schedules in Table~\ref{j:robustness}. Across the 105 non-primary net-return cells in Tables~\ref{j:robustness}, \ref{j:memory}, \ref{j:objective}, \ref{j:longonly} and \ref{j:activationlong}, 19 are positive; the largest is 65.75\%. These descriptive alternatives were not adjusted for selection and remain well below buy-and-hold on matching marks, which ranges from 914.5\% to 920.6\% across Table~\ref{j:robustness}. Some alternative schedules change the sign of selected returns, illustrating sensitivity to execution assumptions. We measure timing sensitivity against buy-and-hold on each matching schedule.

We vary threshold and outer configuration histories separately in Table~\ref{j:memory}. Extending the threshold history from one to two years changes TiRex's annual-selected cumulative return from \JTirexAnnual{} to $65.75\%$, with the forecasts, execution schedule and charge unchanged. This sign reversal shows substantial sensitivity to the history used to estimate threshold scores. We also compare $IR^*$ with net-log-growth selection on the same archive (Table~\ref{j:objective}); the criterion changes both risk efficiency and capital outcomes. In our long-or-flat recalculation (Table~\ref{j:longonly}), five families lose and Moirai and TOTO earn about $0.24\%$ and $0.22\%$. All remain below buy-and-hold.

We hold activation dates fixed and replace forecast directions with reversal in Table~\ref{j:matched}, charging each control's own transitions. Returns improve for Chronos, Chronos-2 and TOTO and fall for the other four families, including TiRex. We assess timing separately through circular shifts of each observed exposure pattern (Table~\ref{j:placebo}); their ranks condition on that pattern.

We additionally recalibrate both rolling fixed-band scores and annual configuration scores with a minimum of ten fully closed episodes in their respective completed historical windows (Table~\ref{j:episodesensitivity}). The rule selects cash in 30 of 56 family--year decisions and changes outcomes in both directions; six of seven family accounts still lose. This is a retrospective sensitivity, not a prospective performance claim. We assess episode concentration by removing the largest realized contributors and repricing each account (Table~\ref{j:concentration}). This ex-post diagnostic measures dependence on a small number of market movements.

\subsection{Additional fixed-policy and activation controls}
We compare adaptive H1 selection with two fixed entry rules in Table~\ref{j:h1policycontrols}. The fee-linked rule requires an absolute H1 edge above 0.2\%; the volatility rule also requires the edge to exceed the sample standard deviation of completed returns within the 512-close context. We evaluate all seven model streams and three active signals on the same origins, eligible contexts, execution marks and account rules.

Both fixed rules lose capital for every model and active signal. The fee-linked model accounts lose between 99.46\% and almost 100\%, with active shares of 8.25--50.17\%. The volatility hurdle reduces activity; losses range from 13.81\% to 99.96\%. Adaptive H1 selection produces smaller losses than both fixed alternatives in six of seven families. TiRex is the exception: the volatility rule loses 13.81\%, compared with 16.52\% under adaptation. The adaptive accounts trade much less frequently, so these comparisons describe the combined differences in entry thresholds and activity.

We retain each model's active dates and replace all active positions with long exposure in Table~\ref{j:activationlong}. Returns improve in four of seven annual accounts and four of seven H1 accounts. Chronos-2's H1 return changes from $-48.09\%$ to $52.28\%$ on identical active dates, showing substantial sensitivity to forecast direction. TOTO's annual return changes from $-25.45\%$ to $26.52\%$; its entire comparison is determined by one two-hour episode, illustrating how a single event can dominate a multi-year account. Other comparisons are unchanged or worse. These conditional controls separate the role of direction from the original activation dates.

\subsection{Uncertainty after threshold reselection}
We replay H1 threshold ranking, cash choices and exposure switching in every resampled history. Table~\ref{j:replay} reports all 28 paired contrasts, with net buy-and-hold as the primary comparator. At the reference 168-row block length, every simultaneous envelope spans zero. The 168-row H1 simultaneous intervals against buy-and-hold are approximately 197--210 annualized log-return percentage points wide; for reversal they are approximately 27--44 points wide. Their simultaneous half-widths are approximately 99--105 and 14--22 percentage points, respectively: a point estimate closer to zero than its half-width cannot exclude zero with that envelope. Under a normal location-shift approximation with the observed standard errors and simultaneous critical value 4.048, 80\% power corresponds to approximate absolute effects of 119--126 percentage points against buy-and-hold and 17--27 against reversal. These are conditional design-specific approximations, not guarantees of power for a new period. The record cannot distinguish the model procedures from the active controls under this conditional resampling design; the observed deficits against buy-and-hold are large but imprecisely estimated. The wide buy-and-hold intervals limit the conclusions that can be drawn from their inclusion of zero.

For annual accounts, we resample realized paired returns while holding annual configuration choices fixed (Table~\ref{j:inference}). For H1, we reselect thresholds while fixing the forecast streams and configuration; Table~\ref{j:blocks} reports block-length sensitivities. Both exercises condition on the archived outputs, calendar-year composition and calibration/main split. We report the corresponding risk, activity and selection records in \ref{j:additional}.

\section{Discussion}
\label{j:discussion}

We connect forecast accuracy, selective exposure and chronological performance on one common record. We find that persistence has the lowest H1 mean absolute error, large forecast edges often follow sharp price moves, and every primary annual-selected and H1 procedure loses capital. The subsequent signed returns differ across streams, with very few observations in some favorable tail bins. Together, these results locate the gap between a favorable conditional tail statistic and successful selection of future trades.

Our selector can choose cash, but a positive historical score still has to be estimated. With sparse exposure, one favorable episode can influence the next threshold or configuration choice. We report active rows, exposure episodes, tail-bin counts and annual choices to show that support directly. The two fixed entry rules trade more frequently and produce larger losses in six of seven families; changing direction on fixed active dates substantially improves some streams. Our results therefore characterize the interaction between forecasts and decision rules.

We also distinguish two effects of transaction costs. Six primary exposure paths remain loss-making when repriced at zero fees, so costs alone do not explain the negative outcomes. Charges then affect both realized wealth and the histories used to select later actions. Recalibrated performance is sensitive to the charge and selection history, with sparse episodes limiting the stability of the resulting comparisons. Fixed-position repricing separates this policy response from fee erosion on unchanged trades.

Our contribution is the joint analysis of sparse forecast tails, chronological configuration transfer and cost-dependent decisions. Common execution marks and active controls let us examine each component on the same record. We report the complete family panel together with sensitivities, distinguishing the performance of the primary selector from the effects of alternative policy choices.

We evaluate one hourly Bitstamp BTC/USD record under a retrospective protocol. Historical checkpoint metadata are incomplete, and pretraining overlap is unresolved. We model execution with delayed minute opens and proportional charges, without historical bid--ask fills, measured latency, financing or market impact. Our long-or-flat and delayed-mark comparisons assess two parts of this scenario. Resampling remains conditional on the archived outputs and calendar-year composition; an untouched evaluation is needed to establish transfer to new observations.

\section{TSFM Lab: reusable evaluation beyond the case study}
\label{j:tsfmlab}
TSFM Lab is a separate Apache-2.0-licensed forecasting evaluation project extending the study's model-testing workflow \cite{wolyniak2026tsfmlab}. It evaluates regular univariate forecasts and offers an optional hypothetical OHLC finance extension. Its next-open-to-target-close contract differs from this study's policy and does not automatically reproduce the empirical results; replication requires the corresponding research code, data, saved predictions and decision specification.

\section{Conclusion}
\label{j:conclusion}

We evaluate seven frozen forecasting pipelines with $IR^*$ threshold adaptation, annual configuration selection, delayed execution and charges on actual exposure changes. Every primary annual-selected and H1 procedure loses net capital. Six primary annual exposure paths also lose when repriced at zero fees, and both fixed H1 rules lose across all seven models. Adaptive H1 selection produces smaller losses than both fixed alternatives in six of seven families, while activation-matched long controls reveal substantial directional differences in some streams. The outcomes therefore depend on activation, direction and selection as well as costs. Training scores show little descriptive rank association with subsequent calendar-period returns, with substantial uncertainty across years.

Large forecast deviations often oppose preceding price changes, although this relationship can arise mechanically when forecasts revert toward the context level. Recalibrated results are sensitive to cost and history settings, and their sparse activity limits their interpretation. We quantify these patterns with common benchmarks, matched activation controls and threshold-replay envelopes. Our conclusions concern the evaluated forecast--policy combinations on this BTC record. We provide the protocol and recorded evidence for replication and further evaluation with choices fixed in advance. TSFM Lab extends the workflow to application-specific evaluation of supported TSFMs and user-supplied models.

\section*{Data, code and reproducibility}
The research code and accompanying software documentation are publicly available in \href{https://github.com/janwolyniak/Zeroshot_forecasting}{Zeroshot\_forecasting} under the \href{https://github.com/janwolyniak/Zeroshot_forecasting/blob/main/LICENSE}{MIT License} included in the repository. We provide the versioned protocol, input hashes, complete family--year choices, reported sensitivity results, execution-coverage records, publication tables and figures, and scripts for preprocessing, model inference and financial replay. Third-party model code and weights retain their respective licenses.

The research workflow can be reproduced using the model-specific forecasting code in the repository and the BTC/USD data available from \href{https://www.bitstamp.net/}{Bitstamp's official website}. Readers can use the supplied preprocessing scripts to construct the hourly inputs, run the forecasting runners and horizon sweeps for the individual model families, and apply the financial evaluation code to the resulting predictions. The repository's \href{https://github.com/janwolyniak/Zeroshot_forecasting/blob/main/SWEEP_RUNBOOK.md}{inference and input-preparation guide} describes this sequence. Our source minute archive was acquired on 22 July 2025; recorded input hashes identify the historical files. The price and archived forecast CSVs are not bundled with the code. Market-data reuse and redistribution remain subject to \href{https://www.bitstamp.net/api/}{Bitstamp's terms}; its published commercial-use policy directs companies to obtain a Data License Agreement. Regenerated predictions may differ from the archived forecasts because some historical checkpoint and seed metadata are incomplete.

\section*{Acknowledgments}
We thank the University of Warsaw Quantitative Finance Research Group for research support and discussion. We also thank the attendees of the International Symposium on Forecasting in Montreal for their valuable insights, which helped improve this research.
\appendix
\setcounter{table}{0}
\renewcommand{\thetable}{\Alph{section}.\arabic{table}}
\renewcommand{\theHtable}{appendix.\Alph{section}.\arabic{table}}
\section{Recorded forecasting pipelines}
\label{j:pipelines}

\begin{table}[htbp]
\centering\footnotesize
\caption{Retained forecasting pipelines. C denotes the closing-price channel and OHLCV the past channels of the same BTC record. Every context contains 512 observations; weights are frozen. The financial experiment uses the saved predictions identified by the input-hash manifest. Source: retained inference metadata and the family references.}
\label{j:roster}
\setlength{\tabcolsep}{3pt}
\begin{tabular}{@{}p{0.14\linewidth}p{0.46\linewidth}p{0.10\linewidth}p{0.20\linewidth}@{}}
\toprule
Family & Recorded release/settings & Inputs & Horizons\\
\midrule
Chronos & T5-mini; 40 sampled paths, median & C & 1, 3, 5, 20\\
Chronos-2 & amazon/chronos-2; mean output; future covariates disabled & OHLCV & 1, 3, 5, 20, 40\\
Moirai & 1.1-R-small; patch 16, ten samples, median & C & 1, 3, 5, 20\\
TimesFM & Saved TimesFM stream; per-context input normalization & C & 1, 3, 5, 20\\
TiRex & NX-AI/TiRex; optional external normalization disabled & C & 1\\
TOTO & Toto-Open-Base-1.0; mean output & OHLCV & 1, 3, 5, 20\\
TTM & Granite TTM-r2; leading steps of native 96-step output & C & 1, 3, 5, 20\\
\bottomrule
\end{tabular}
\end{table}

We document the recorded releases and inference settings in Table~\ref{j:roster}. Our retained metadata omit some immutable weight revisions and historical random seeds, including the TimesFM checkpoint name and the resolved TTM weight branch. We identify the financial replay inputs by archive hashes, which cannot recover these missing settings or quantify repeated-run variability. For TTM, we record disabled external preprocessor scaling alongside the implementation's internal context scaling.

From the family papers and model releases, we document broad multi-domain training collections, including a Bitcoin dataset in the TTM-r2 training description. We cannot determine observation-level overlap with our evaluation record. We therefore interpret cross-family comparisons as comparisons of the recorded pipelines, with their unequal native inputs, checkpoints and output reductions.

\setcounter{table}{0}
\section{Complete financial and selection diagnostics}
\label{j:additional}

We report information ratios, risk and activity measures for every primary path and control in Tables~\ref{j:risk} and~\ref{j:activity}. We measure maximum underwater duration from a running equity high, including unresolved time through the final mark. In Table~\ref{j:annual}, we report calendar-period cumulative returns, including the partial initial and terminal years.
{\footnotesize
\setlength{\tabcolsep}{2pt}
\begin{longtable}{@{}lrrrrrrr@{}}
\caption{Standard full-path risk and activity statistics for all 19 strategies and controls. Volatility and positive-loss MDD are percentages. $IR^*$ and $IR^{**}$ are the study's compounded-growth ratios. Act. IR is the conventional annualized arithmetic mean model-minus-net-buy-and-hold return divided by the standard deviation of that return difference; it is distinct from $IR^*$. Maximum underwater duration (U/W) is in elapsed years and includes unresolved terminal declines. All ratios are unitless; undefined denominators are shown as dashes. Entries in the $IR^{***}$ column are multiplied by 1,000 and use unrounded saved metrics and elapsed years. Continuous measures are rounded to two decimals; displayed 0.00 may represent a nonzero value after rounding. Source: frozen-forecast decision-layer replay.}\label{j:risk}\\
\toprule
Path & ASD (\%) & $IR^*$ & $IR^{**}$ & $IR^{***}$ & Act. IR & MDD (\%) & U/W \\
\midrule
\endfirsthead
\toprule
Path & ASD (\%) & $IR^*$ & $IR^{**}$ & $IR^{***}$ & Act. IR & MDD (\%) & U/W \\
\midrule
\endhead
\bottomrule
\endfoot
\multicolumn{8}{l}{\textit{Annual configuration selection}} \\
Chronos & 4.06 & -0.45 & -0.06 & -0.15 & -0.82 & 13.28 & 7.45 \\
Chronos-2 & 8.92 & -0.91 & -0.16 & -1.70 & -0.90 & 47.45 & 7.49 \\
Moirai & 10.86 & -0.09 & 0.00 & -0.01 & -0.81 & 22.46 & 5.35 \\
TimesFM & 5.18 & -0.47 & -0.06 & -0.19 & -0.83 & 19.76 & 7.45 \\
TiRex & 8.58 & -0.12 & 0.00 & -0.01 & -0.81 & 26.43 & 6.66 \\
TOTO & 8.44 & -0.46 & -0.07 & -0.49 & -0.83 & 25.45 & 5.35 \\
TTM & 9.68 & -0.10 & 0.00 & 0.00 & -0.80 & 26.59 & 7.41 \\
\multicolumn{8}{l}{\textit{Common H1 policy}} \\
Chronos & 4.94 & -0.29 & -0.03 & -0.07 & -0.81 & 14.45 & 5.35 \\
Chronos-2 & 11.43 & -0.73 & -0.13 & -1.43 & -0.88 & 48.09 & 7.46 \\
Moirai & 13.44 & -0.13 & -0.01 & -0.04 & -0.82 & 32.43 & 3.11 \\
TimesFM & 7.58 & -0.08 & 0.00 & 0.00 & -0.80 & 21.10 & 4.26 \\
TiRex & 11.70 & -0.20 & -0.02 & -0.05 & -0.83 & 31.94 & 6.66 \\
TOTO & 2.52 & -0.12 & -0.01 & 0.00 & -0.80 & 5.21 & 7.45 \\
TTM & 8.28 & -0.42 & -0.05 & -0.23 & -0.84 & 28.95 & 7.42 \\
\multicolumn{8}{l}{\textit{Matched financial controls}} \\
Buy-and-hold BTC & 69.25 & 0.52 & 0.25 & 38.71 & -- & 77.22 & 2.31 \\
Momentum & 10.69 & -0.59 & -0.09 & -0.98 & -0.86 & 41.64 & 5.73 \\
Reversal & 6.86 & -0.08 & 0.00 & 0.00 & -0.79 & 14.69 & 4.17 \\
Context mean & 23.21 & -0.54 & -0.09 & -1.64 & -0.96 & 75.62 & 6.67 \\
Cash & 0.00 & -- & -- & -- & -0.79 & 0.00 & 0.00 \\
\end{longtable}
}

{\footnotesize
\setlength{\tabcolsep}{4pt}
\begin{longtable}{@{}lrrrrr@{}}
\caption{Supplementary full-path activity statistics. Sharpe uses arithmetic net returns relative to zero-return cash and is separate from the study's IR objectives. Turnover counts exposure-unit changes, including entry and terminal liquidation. Episodes are completed constant-direction exposure intervals; Win is the percentage with positive attributed net return, and Mean is the arithmetic mean net episode return in percent. Undefined ratios are shown as dashes. Continuous measures are rounded to two decimals; displayed 0.00 may represent a nonzero value after rounding. Source: frozen-forecast decision-layer replay.}\label{j:activity}\\
\toprule
Path & Sharpe & Turnover & Episodes & Win (\%) & Mean (\%) \\
\midrule
\endfirsthead
\toprule
Path & Sharpe & Turnover & Episodes & Win (\%) & Mean (\%) \\
\midrule
\endhead
\bottomrule
\endfoot
\multicolumn{6}{l}{\textit{Annual configuration selection}} \\
Chronos & -0.43 & 14 & 7 & 28.57 & -1.89 \\
Chronos-2 & -0.91 & 148 & 74 & 35.14 & -0.83 \\
Moirai & -0.03 & 70 & 35 & 42.86 & -0.08 \\
TimesFM & -0.45 & 26 & 13 & 46.15 & -1.27 \\
TiRex & -0.08 & 44 & 22 & 40.91 & -0.18 \\
TOTO & -0.41 & 2 & 1 & 0.00 & -25.45 \\
TTM & -0.05 & 132 & 66 & 51.52 & -0.09 \\
\multicolumn{6}{l}{\textit{Common H1 policy}} \\
Chronos & -0.26 & 50 & 25 & 44.00 & -0.39 \\
Chronos-2 & -0.70 & 96 & 48 & 31.25 & -1.25 \\
Moirai & -0.06 & 124 & 62 & 58.06 & -0.08 \\
TimesFM & -0.04 & 84 & 42 & 57.14 & -0.04 \\
TiRex & -0.15 & 118 & 59 & 38.98 & -0.22 \\
TOTO & -0.11 & 16 & 8 & 25.00 & -0.28 \\
TTM & -0.38 & 80 & 40 & 47.50 & -0.60 \\
\multicolumn{6}{l}{\textit{Matched financial controls}} \\
Buy-and-hold BTC & 0.79 & 2 & 1 & 100.00 & 918.57 \\
Momentum & -0.55 & 110 & 55 & 41.82 & -0.80 \\
Reversal & -0.05 & 134 & 67 & 50.75 & -0.04 \\
Context mean & -0.46 & 374 & 187 & 59.36 & -0.40 \\
Cash & -- & 0 & 0 & -- & -- \\
\end{longtable}
}

\begin{table}[htbp]
\centering\footnotesize
\caption{Calendar-year net returns in percent for the annual configuration selection procedures and buy-and-hold BTC. The first and final calendar years are partial; exact zero returns include years spent in cash. Continuous measures are rounded to two decimals; displayed 0.00 may represent a nonzero value after rounding. Source: frozen-forecast decision-layer replay.}
\label{j:annual}
\setlength{\tabcolsep}{4pt}
\begin{tabular}{@{}lrrrrrrrr@{}}
\toprule
Family & 2018* & 2019 & 2020 & 2021 & 2022 & 2023 & 2024 & 2025* \\
\midrule
Chronos & -9.31 & 0.00 & 0.00 & -0.01 & -2.45 & 0.65 & -2.15 & 0.00 \\
Chronos-2 & -32.58 & -14.41 & 0.00 & 2.07 & 0.47 & 0.00 & -10.10 & -0.43 \\
Moirai & 4.92 & 0.00 & 1.70 & -11.33 & 0.00 & -1.53 & 0.00 & 0.00 \\
TimesFM & 2.57 & 0.00 & -16.96 & 0.00 & 0.00 & 0.00 & 0.38 & -2.64 \\
TiRex & 12.72 & -3.00 & -13.08 & 0.00 & 0.00 & 0.00 & 0.00 & -2.58 \\
TOTO & 0.00 & 0.00 & -25.45 & 0.00 & 0.00 & 0.00 & 0.00 & 0.00 \\
TTM & 1.93 & -3.31 & 0.00 & 0.00 & 0.00 & 1.63 & -7.26 & 0.00 \\
Buy-and-hold BTC & -68.17 & 93.89 & 305.42 & 58.37 & -63.88 & 157.16 & 120.80 & 25.33 \\
\bottomrule
\end{tabular}
\end{table}

We report all annual configuration choices in Table~\ref{j:folds}, using the last completed training interval available before each calendar boundary as the selection endpoint. We retain cash choices as explicit procedure outcomes.
{\footnotesize
\setlength{\tabcolsep}{4pt}
\begin{longtable}{@{}lrrrrrrr@{}}
\caption{All annual outer-fold choices. A choice uses only candidate returns completed before its calendar-year boundary and at most 24 preceding calendar months. H is the forecast horizon; F/M means first/mean reduction. The training score is unitless $IR^*$, evaluated on the permitted history. Active rows and fully closed same-direction episodes belong to each selected candidate training window; crossing-boundary episodes are excluded. The Last completed column gives the UTC date of the final permitted training return; immutable exact timestamps remain in the receipt. Source: frozen-forecast decision-layer replay.}\label{j:folds}\\
\toprule
Family & Year & Choice & Train rows & Last completed & Train $IR^*$ & Active & Episodes \\
\midrule
\endfirsthead
\toprule
Family & Year & Choice & Train rows & Last completed & Train $IR^*$ & Active & Episodes \\
\midrule
\endhead
\bottomrule
\endfoot
Chronos & 2018 & H5/M & 8,209 & 2017-12-30 & 0.26 & 25 & 20 \\
Chronos & 2019 & Cash & 16,456 & 2018-12-31 & 0.00 & 0 & 0 \\
Chronos & 2020 & H3/F & 17,007 & 2019-12-31 & 0.69 & 1 & 1 \\
Chronos & 2021 & H20/F & 17,542 & 2020-12-31 & 0.82 & 3 & 3 \\
Chronos & 2022 & H20/F & 17,542 & 2021-12-31 & 0.81 & 4 & 4 \\
Chronos & 2023 & H20/M & 17,518 & 2022-12-31 & 0.23 & 17 & 15 \\
Chronos & 2024 & H20/M & 17,518 & 2023-12-31 & 0.43 & 2 & 2 \\
Chronos & 2025 & Cash & 17,542 & 2024-12-31 & 0.00 & 0 & 0 \\
Chronos-2 & 2018 & H20/M & 8,209 & 2017-12-30 & 0.95 & 86 & 38 \\
Chronos-2 & 2019 & H40/M & 16,456 & 2018-12-31 & 0.03 & 515 & 181 \\
Chronos-2 & 2020 & Cash & 17,007 & 2019-12-31 & 0.00 & 0 & 0 \\
Chronos-2 & 2021 & H20/M & 17,542 & 2020-12-31 & 0.02 & 5 & 4 \\
Chronos-2 & 2022 & H20/M & 17,542 & 2021-12-31 & 0.10 & 38 & 27 \\
Chronos-2 & 2023 & H20/F & 17,518 & 2022-12-31 & 0.38 & 16 & 15 \\
Chronos-2 & 2024 & H1/F & 17,518 & 2023-12-31 & 0.59 & 6 & 5 \\
Chronos-2 & 2025 & H20/F & 17,542 & 2024-12-31 & 0.17 & 3 & 3 \\
Moirai & 2018 & H1/F & 8,209 & 2017-12-30 & 0.99 & 32 & 18 \\
Moirai & 2019 & H5/F & 16,456 & 2018-12-31 & 0.65 & 37 & 21 \\
Moirai & 2020 & H3/M & 17,007 & 2019-12-31 & 1.16 & 33 & 20 \\
Moirai & 2021 & H3/M & 17,542 & 2020-12-31 & 0.24 & 25 & 10 \\
Moirai & 2022 & Cash & 17,542 & 2021-12-31 & 0.00 & 0 & 0 \\
Moirai & 2023 & H1/F & 17,518 & 2022-12-31 & 0.63 & 68 & 25 \\
Moirai & 2024 & Cash & 17,518 & 2023-12-31 & 0.00 & 0 & 0 \\
Moirai & 2025 & H5/F & 17,542 & 2024-12-31 & 0.33 & 23 & 8 \\
TimesFM & 2018 & H1/F & 8,209 & 2017-12-30 & 0.43 & 65 & 34 \\
TimesFM & 2019 & H1/F & 16,456 & 2018-12-31 & 0.40 & 70 & 39 \\
TimesFM & 2020 & H1/F & 17,007 & 2019-12-31 & 0.35 & 5 & 5 \\
TimesFM & 2021 & Cash & 17,542 & 2020-12-31 & 0.00 & 0 & 0 \\
TimesFM & 2022 & Cash & 17,542 & 2021-12-31 & 0.00 & 0 & 0 \\
TimesFM & 2023 & H1/F & 17,518 & 2022-12-31 & 0.56 & 49 & 34 \\
TimesFM & 2024 & H20/M & 17,518 & 2023-12-31 & 0.51 & 26 & 14 \\
TimesFM & 2025 & H20/M & 17,542 & 2024-12-31 & 0.20 & 11 & 6 \\
TiRex & 2018 & H1/F & 8,209 & 2017-12-30 & 1.09 & 73 & 39 \\
TiRex & 2019 & H1/F & 16,456 & 2018-12-31 & 0.95 & 101 & 52 \\
TiRex & 2020 & H1/F & 17,007 & 2019-12-31 & 0.39 & 29 & 14 \\
TiRex & 2021 & Cash & 17,542 & 2020-12-31 & 0.00 & 0 & 0 \\
TiRex & 2022 & Cash & 17,542 & 2021-12-31 & 0.00 & 0 & 0 \\
TiRex & 2023 & Cash & 17,518 & 2022-12-31 & 0.00 & 0 & 0 \\
TiRex & 2024 & Cash & 17,518 & 2023-12-31 & 0.00 & 0 & 0 \\
TiRex & 2025 & H1/F & 17,542 & 2024-12-31 & 0.11 & 21 & 11 \\
TOTO & 2018 & Cash & 8,209 & 2017-12-30 & 0.00 & 0 & 0 \\
TOTO & 2019 & H5/M & 16,456 & 2018-12-31 & 0.00 & 10 & 7 \\
TOTO & 2020 & H3/M & 17,007 & 2019-12-31 & 0.87 & 7 & 7 \\
TOTO & 2021 & Cash & 17,542 & 2020-12-31 & 0.00 & 0 & 0 \\
TOTO & 2022 & Cash & 17,542 & 2021-12-31 & 0.00 & 0 & 0 \\
TOTO & 2023 & Cash & 17,518 & 2022-12-31 & 0.00 & 0 & 0 \\
TOTO & 2024 & Cash & 17,518 & 2023-12-31 & 0.00 & 0 & 0 \\
TOTO & 2025 & Cash & 17,542 & 2024-12-31 & 0.00 & 0 & 0 \\
TTM & 2018 & H5/M & 8,209 & 2017-12-30 & 0.81 & 215 & 86 \\
TTM & 2019 & H5/M & 16,456 & 2018-12-31 & 0.49 & 355 & 122 \\
TTM & 2020 & Cash & 17,007 & 2019-12-31 & 0.00 & 0 & 0 \\
TTM & 2021 & Cash & 17,542 & 2020-12-31 & 0.00 & 0 & 0 \\
TTM & 2022 & Cash & 17,542 & 2021-12-31 & 0.00 & 0 & 0 \\
TTM & 2023 & H20/M & 17,518 & 2022-12-31 & 0.20 & 46 & 27 \\
TTM & 2024 & H20/M & 17,518 & 2023-12-31 & 0.34 & 22 & 12 \\
TTM & 2025 & H1/F & 17,542 & 2024-12-31 & 0.31 & 15 & 11 \\
\end{longtable}
}

Table~\ref{j:banddistribution} reports the distribution of selected bands by calendar year. Counts pool family--decision rows with a noncash band and include flat positions; they are not trade counts.
\begin{table}[htbp]
\centering\footnotesize
\caption{Temporal distribution of selected fixed bands among the seven original annual-selected family procedures. Counts pool family--decision rows on which the annual choice is a model and its rolling selector chooses a noncash band, including rows on which that band produces a flat position. Shares are conditional on these selected-band rows, not market hours or active trades; a single market timestamp can contribute up to seven family rows. The first and last years are partial. Source: selected-band histories reconstructed from the archived forecasts and original annual configuration choices.}
\label{j:banddistribution}
\begin{tabular}{@{}lrrl@{}}
\toprule
Year & Selected-band rows & Distinct bands & Three most frequent bands: share (\%) \\
\midrule
2018 & 49,448 & 10 & 1.00\%: 20.79, 2.50\%: 17.19, 2.00\%: 16.41 \\
2019 & 34,112 & 10 & 1.50\%: 24.48, 3.00\%: 20.17, 15.00\%: 18.93 \\
2020 & 25,956 & 9 & 1.50\%: 38.89, 2.50\%: 27.20, 17.50\%: 27.16 \\
2021 & 18,990 & 9 & 2.00\%: 36.07, 10.00\%: 28.62, 1.50\%: 21.98 \\
2022 & 9,446 & 5 & 3.00\%: 57.47, 7.00\%: 25.40, 5.00\%: 9.86 \\
2023 & 27,823 & 10 & 2.00\%: 39.70, 4.00\%: 17.37, 20.00\%: 14.17 \\
2024 & 23,027 & 8 & 3.00\%: 36.89, 4.00\%: 22.66, 1.50\%: 20.74 \\
2025 & 23,940 & 8 & 3.00\%: 21.85, 17.50\%: 20.00, 1.50\%: 20.00 \\
\bottomrule
\end{tabular}
\end{table}

For the ten-episode sensitivity, an episode is a constant-direction nonzero position entered and closed wholly within the relevant historical scoring window. The closing transition must be completed before the score is evaluated; calibration and main accounts are treated as separate paths. The threshold rule applies the gate to each fixed-band history, while annual selection applies it to each prequential candidate configuration. The cash choice remains available and all switching and liquidation charges are recalculated.
\begin{table}[htbp]
\centering\footnotesize
\caption{Ten-episode sensitivity of annual configuration selection. Each fixed-band score and each annual configuration score may displace cash only after at least ten fully closed, constant-direction episodes within its own completed historical window. The baseline has no episode minimum. Returns are cumulative net percentages at one-minute delayed marks and a 0.1\% charge; each recalculated policy pays its own switching and terminal liquidation costs. Both selectors use the same archived forecasts. Results are retrospective sensitivities, not evidence of a prospective advantage. Source: archived-forecast replay with the ten-episode selection constraint and the original unconstrained baseline.}
\label{j:episodesensitivity}
\begin{tabular}{@{}lrrrr@{}}
\toprule
Family & Baseline net & Ten-episode net & Active rows & Episodes \\
\midrule
Chronos & -12.88 & -15.86 & 19 & 15 \\
Chronos-2 & -47.03 & -21.85 & 130 & 91 \\
Moirai & -6.84 & -53.74 & 445 & 123 \\
TimesFM & -16.76 & -14.16 & 45 & 26 \\
TiRex & -7.42 & 3.36 & 161 & 92 \\
TOTO & -25.45 & -3.43 & 1 & 1 \\
TTM & -7.11 & -9.79 & 323 & 75 \\
\bottomrule
\end{tabular}
\end{table}

We separate fixed-position fee repricing from complete policy recalibration in Tables~\ref{j:fixedfees} and~\ref{j:robustness}. We vary threshold and outer-selection histories independently in Table~\ref{j:memory}, and remove short positions before recalculating decision histories in Table~\ref{j:longonly}.
\begin{table}[htbp]
\centering\footnotesize
\caption{Accounting-only fee sensitivity for unchanged primary annual positions. All cells are cumulative net returns in percent; candidate histories and positions remain those selected under the primary 0.1\% charge. This differs from Table~\ref{j:robustness}, which recalibrates the policy under each charge. Source: frozen-forecast decision-layer replay.}
\label{j:fixedfees}
\setlength{\tabcolsep}{4pt}
\begin{tabular}{@{}lrrrrr@{}}
\toprule
Family & 0 bp & 5 bp & 10 bp & 20 bp & 30 bp \\
\midrule
Chronos & -11.65 & -12.27 & -12.88 & -14.09 & -15.29 \\
Chronos-2 & -38.58 & -42.96 & -47.03 & -54.33 & -60.63 \\
Moirai & -0.08 & -3.51 & -6.84 & -13.14 & -19.03 \\
TimesFM & -14.56 & -15.67 & -16.76 & -18.90 & -20.98 \\
TiRex & -3.25 & -5.36 & -7.42 & -11.41 & -15.23 \\
TOTO & -25.30 & -25.37 & -25.45 & -25.60 & -25.74 \\
TTM & 6.01 & -0.77 & -7.11 & -18.61 & -28.70 \\
\bottomrule
\end{tabular}
\end{table}

\begin{table}[htbp]
\centering\footnotesize
\caption{Net-return sensitivity in percent. Fee columns use one-minute delayed marks; delay columns retain a 0.1\% charge. Candidate histories and the annual configuration selector are recalculated for each condition. Buy-and-hold uses that condition's own delayed marks and charge, including its entry and terminal exit. The main threshold window is 8,760 prior rows and outer training spans at most 24 calendar months. Source: frozen-forecast decision-layer replay.}
\label{j:robustness}
\setlength{\tabcolsep}{4pt}
\begin{tabular}{@{}lrrrrrrr@{}}
\toprule
Family & 0 bp & 5 bp & 10 bp & 20 bp & 30 bp & 5 min & 60 min \\
\midrule
Chronos & -37.81 & -4.48 & -12.88 & -16.86 & -8.36 & 1.00 & -3.72 \\
Chronos-2 & -38.63 & -49.16 & -47.03 & -7.73 & -30.07 & -20.77 & -12.03 \\
Moirai & -47.08 & -38.83 & -6.84 & -14.09 & 2.70 & -31.37 & -45.91 \\
TimesFM & -30.73 & 0.18 & -16.76 & -3.05 & -17.62 & -0.87 & 33.69 \\
TiRex & -30.39 & -6.77 & -7.42 & 2.35 & 8.28 & -15.70 & 33.56 \\
TOTO & -54.92 & -28.22 & -25.45 & -25.60 & -25.74 & -10.67 & -19.25 \\
TTM & 4.83 & -25.41 & -7.11 & -25.68 & -27.75 & -4.96 & 5.48 \\
Buy-and-hold BTC & 920.61 & 919.59 & 918.57 & 916.53 & 914.50 & 918.31 & 920.34 \\
\bottomrule
\end{tabular}
\end{table}

\begin{table}[htbp]
\centering\footnotesize
\caption{Net-return sensitivity in percent to threshold history and outer training length. W is the preceding return-row count; T is the maximum preceding calendar months used for annual configuration choice. All rows retain one-minute delayed marks and a 0.1\% charge. Source: frozen-forecast decision-layer replay.}
\label{j:memory}
\setlength{\tabcolsep}{4pt}
\begin{tabular}{@{}lrrrrr@{}}
\toprule
Family & W=4,368 & W=8,760 & W=17,520 & T=12m & T=36m \\
\midrule
Chronos & -27.20 & -12.88 & -14.15 & -16.01 & -12.72 \\
Chronos-2 & -27.92 & -47.03 & -22.90 & -33.53 & -41.82 \\
Moirai & -38.39 & -6.84 & 6.67 & -27.20 & -33.31 \\
TimesFM & -18.23 & -16.76 & -16.38 & -3.75 & -17.07 \\
TiRex & -13.94 & -7.42 & 65.75 & 7.67 & -4.97 \\
TOTO & -4.92 & -25.45 & -26.48 & -5.93 & -14.10 \\
TTM & -37.68 & -7.11 & -21.22 & -23.38 & -34.12 \\
\bottomrule
\end{tabular}
\end{table}

{\footnotesize
\setlength{\tabcolsep}{2pt}
\begin{longtable}{@{}lrrrrrrr@{}}
\caption{Decision-objective comparison in the annual-selection and common H1 panels on the fixed forecast archive. Candidate histories and financial positions are recalculated under each indicated objective. Net return, ARC and positive-loss MDD are percentages; $IR^*$ and $IR^{**}$ are unitless full-path diagnostics, distinct from their rolling selection scores. Every supplied family--objective combination is shown. Entries in the $IR^{***}$ column are multiplied by 1,000 and use unrounded saved metrics and elapsed years. Continuous measures are rounded to two decimals; displayed 0.00 may represent a nonzero value after rounding. Source: frozen-forecast decision-layer replay.}\label{j:objective}\\
\toprule
Family & Objective & Net & ARC & $IR^*$ & $IR^{**}$ & $IR^{***}$ & MDD \\
\midrule
\endfirsthead
\toprule
Family & Objective & Net & ARC & $IR^*$ & $IR^{**}$ & $IR^{***}$ & MDD \\
\midrule
\endhead
\bottomrule
\endfoot
\multicolumn{8}{l}{\textit{Annual configuration selection}} \\
Chronos & $IR^*$ & -12.88 & -1.82 & -0.45 & -0.06 & -0.15 & 13.28 \\
Chronos & Log growth & -2.46 & -0.33 & -0.39 & -0.05 & -0.04 & 2.55 \\
Chronos-2 & $IR^*$ & -47.03 & -8.13 & -0.91 & -0.16 & -1.70 & 47.45 \\
Chronos-2 & Log growth & -43.10 & -7.25 & -0.58 & -0.10 & -0.94 & 43.63 \\
Moirai & $IR^*$ & -6.84 & -0.94 & -0.09 & 0.00 & -0.01 & 22.46 \\
Moirai & Log growth & -46.74 & -8.07 & -0.49 & -0.07 & -0.72 & 58.98 \\
TimesFM & $IR^*$ & -16.76 & -2.42 & -0.47 & -0.06 & -0.19 & 19.76 \\
TimesFM & Log growth & -23.44 & -3.50 & -0.58 & -0.07 & -0.36 & 29.81 \\
TiRex & $IR^*$ & -7.42 & -1.02 & -0.12 & 0.00 & -0.01 & 26.43 \\
TiRex & Log growth & -7.72 & -1.07 & -0.11 & 0.00 & -0.01 & 35.95 \\
TOTO & $IR^*$ & -25.45 & -3.84 & -0.46 & -0.07 & -0.49 & 25.45 \\
TOTO & Log growth & -25.45 & -3.84 & -0.46 & -0.07 & -0.49 & 25.45 \\
TTM & $IR^*$ & -7.11 & -0.98 & -0.10 & 0.00 & 0.00 & 26.59 \\
TTM & Log growth & -24.59 & -3.70 & -0.22 & -0.02 & -0.09 & 43.06 \\
\multicolumn{8}{l}{\textit{Common H1 policy}} \\
Chronos & $IR^*$ & -10.11 & -1.41 & -0.29 & -0.03 & -0.07 & 14.45 \\
Chronos & Log growth & -19.27 & -2.82 & -0.42 & -0.04 & -0.23 & 26.59 \\
Chronos-2 & $IR^*$ & -48.09 & -8.38 & -0.73 & -0.13 & -1.43 & 48.09 \\
Chronos-2 & Log growth & -55.62 & -10.28 & -0.86 & -0.16 & -2.17 & 55.97 \\
Moirai & $IR^*$ & -11.93 & -1.68 & -0.13 & -0.01 & -0.04 & 32.43 \\
Moirai & Log growth & -46.34 & -7.97 & -0.52 & -0.08 & -0.86 & 51.69 \\
TimesFM & $IR^*$ & -4.55 & -0.62 & -0.08 & 0.00 & 0.00 & 21.10 \\
TimesFM & Log growth & -14.74 & -2.11 & -0.26 & -0.02 & -0.05 & 32.31 \\
TiRex & $IR^*$ & -16.52 & -2.38 & -0.20 & -0.02 & -0.05 & 31.94 \\
TiRex & Log growth & -15.97 & -2.30 & -0.17 & -0.01 & -0.03 & 38.63 \\
TOTO & $IR^*$ & -2.29 & -0.31 & -0.12 & -0.01 & 0.00 & 5.21 \\
TOTO & Log growth & -4.14 & -0.56 & -0.21 & -0.02 & -0.01 & 7.00 \\
TTM & $IR^*$ & -23.13 & -3.45 & -0.42 & -0.05 & -0.23 & 28.95 \\
TTM & Log growth & -32.78 & -5.16 & -0.51 & -0.07 & -0.49 & 37.57 \\
\end{longtable}
}

\begin{table}[htbp]
\centering\footnotesize
\caption{Long-only sensitivity. Negative forecast edges are disabled before candidate histories, threshold selection and annual configuration choice are recalculated. Net, ARC, MDD and Active are percentages. The long--short column is the primary annual procedure; both use one-minute delayed marks and a 0.1\% charge. Source: frozen-forecast decision-layer replay.}
\label{j:longonly}
\setlength{\tabcolsep}{4pt}
\begin{tabular}{@{}lrrrrr@{}}
\toprule
Family & Long--short Net & Long-only Net & ARC & MDD & Active \\
\midrule
Chronos & -12.88 & -0.18 & -0.02 & 0.18 & 0.00 \\
Chronos-2 & -47.03 & -7.99 & -1.10 & 20.57 & 0.28 \\
Moirai & -6.84 & 0.24 & 0.03 & 22.46 & 0.20 \\
TimesFM & -16.76 & -16.01 & -2.30 & 22.83 & 0.03 \\
TiRex & -7.42 & -8.54 & -1.19 & 26.43 & 0.07 \\
TOTO & -25.45 & 0.22 & 0.03 & 7.70 & 0.01 \\
TTM & -7.11 & -16.27 & -2.34 & 33.84 & 0.30 \\
\bottomrule
\end{tabular}
\end{table}

We assess selected direction, matched activity and conditional timing in Tables~\ref{j:mechanism},~\ref{j:matched} and~\ref{j:placebo}. In Table~\ref{j:concentration}, we reprice accounts after deleting their largest observed episode contributors. We report these distinct counterfactuals as diagnostics rather than interchangeable significance tests.
\begin{table}[htbp]
\centering\footnotesize
\caption{Activated H1 forecast diagnostics. Active rows are selected nonzero positions; signed return is the mean position times the delayed execution-mark asset return before charges, in basis points. Active direction is the percent with positive signed executed return. Reversal share is the percent of active positions opposing the preceding close return. These are descriptive conditional quantities, not causal effects. Source: frozen-forecast decision-layer replay.}
\label{j:mechanism}
\setlength{\tabcolsep}{4pt}
\begin{tabular}{@{}lrrrr@{}}
\toprule
Family & Active rows & Direction (\%) & Signed return (bp) & Reversal (\%) \\
\midrule
Chronos & 27 & 44.44 & -17.49 & 55.56 \\
Chronos-2 & 63 & 44.44 & -80.28 & 66.67 \\
Moirai & 145 & 50.34 & 4.58 & 74.48 \\
TimesFM & 60 & 58.33 & 9.90 & 76.67 \\
TiRex & 109 & 45.87 & -1.01 & 59.63 \\
TOTO & 13 & 38.46 & -3.68 & 38.46 \\
TTM & 80 & 48.75 & -19.65 & 71.25 \\
\bottomrule
\end{tabular}
\end{table}

\begin{table}[htbp]
\centering\footnotesize
\caption{Activation-matched reversal diagnostic. The model's nonzero exposure times are held fixed while direction is replaced by the opposite of the preceding close return (unchanged-price rows retain model direction). Each resulting path is repriced with its own actual turnover and terminal exit. Net returns and direction agreement are percentages. This conditions on model-selected timing and does not define an independently selected reversal strategy. Source: frozen-forecast decision-layer replay.}
\label{j:matched}
\setlength{\tabcolsep}{4pt}
\begin{tabular}{@{}lrrrrrr@{}}
\toprule
Family & Model Net & Reversal Net & Model TO & Reversal TO & Active & Agree \\
\midrule
Chronos & -12.88 & 17.89 & 14 & 16 & 8 & 50.00 \\
Chronos-2 & -47.03 & 12.12 & 148 & 228 & 147 & 66.67 \\
Moirai & -6.84 & -25.47 & 70 & 114 & 77 & 72.73 \\
TimesFM & -16.76 & -21.12 & 26 & 32 & 19 & 68.42 \\
TiRex & -7.42 & -24.06 & 44 & 64 & 42 & 66.67 \\
TOTO & -25.45 & 18.36 & 2 & 4 & 2 & 50.00 \\
TTM & -7.11 & -12.73 & 132 & 360 & 273 & 64.84 \\
\bottomrule
\end{tabular}
\end{table}

\begin{table}[htbp]
\centering\footnotesize
\caption{Conditional timing-placebo diagnostic for annual procedures. A total of 499 distant circular shifts preserve each observed exposure pattern's active share and circular holding geometry. Every shifted account is repriced at 0.1\%, including entry and exit. Observed return, the null median and the null 2.5th--97.5th percentile range are cumulative percentages. The rank probability is $(1+\#\{G^*\geq G\})/500$, conditional on the original position pattern; it does not correct configuration selection. The final column reports actual turnover across the shifted accounts. Source: frozen-forecast decision-layer replay.}
\label{j:placebo}
\setlength{\tabcolsep}{4pt}
\begin{tabular}{@{}lrrrrr@{}}
\toprule
Family & Observed & Null median & Null 2.50--97.50\% & $p_{rank}$ & Null turnover \\
\midrule
Chronos & -12.88 & -1.39 & [-5.08, 2.70] & 1.00 & 14--14 \\
Chronos-2 & -47.03 & -13.77 & [-28.08, 3.48] & 1.00 & 148--150 \\
Moirai & -6.84 & -6.44 & [-18.78, 5.53] & 0.52 & 70--70 \\
TimesFM & -16.76 & -2.67 & [-8.78, 3.34] & 1.00 & 26--26 \\
TiRex & -7.42 & -4.56 & [-13.65, 6.80] & 0.81 & 44--44 \\
TOTO & -25.45 & -0.20 & [-1.87, 1.81] & 1.00 & 2--2 \\
TTM & -7.11 & -12.91 & [-32.24, 9.78] & 0.26 & 132--132 \\
\bottomrule
\end{tabular}
\end{table}

\begin{table}[htbp]
\centering\footnotesize
\caption{Exposure-episode concentration stress for all annual procedures. Episodes are ranked by observed net log contribution; the highest one, up to five or up to ten episodes are set to flat and the altered path is repriced, including its changed turnover. Returns are cumulative percentages. Removing all available episodes leaves cash. This is an ex-post sensitivity, not an implementable selection rule or a causal attribution. Source: frozen-forecast decision-layer replay.}
\label{j:concentration}
\setlength{\tabcolsep}{4pt}
\begin{tabular}{@{}lrrrrr@{}}
\toprule
Family & Episodes & Original & Drop top 1 & Drop top 5 & Drop top 10 \\
\midrule
Chronos & 7 & -12.88 & -14.42 & -11.23 & 0.00 \\
Chronos-2 & 74 & -47.03 & -49.52 & -55.24 & -57.61 \\
Moirai & 35 & -6.84 & -19.95 & -33.19 & -40.26 \\
TimesFM & 13 & -16.76 & -19.81 & -22.08 & -20.31 \\
TiRex & 22 & -7.42 & -20.94 & -32.41 & -34.78 \\
TOTO & 1 & -25.45 & 0.00 & 0.00 & 0.00 \\
TTM & 66 & -7.11 & -14.47 & -25.47 & -32.01 \\
\bottomrule
\end{tabular}
\end{table}

We report the additional decision-rule diagnostics in Tables~\ref{j:h1policycontrols} and~\ref{j:activationlong}. We remove rolling threshold estimation with fixed H1 hurdles, and change direction on the original trading dates with activation-matched long exposure. We use the original common execution intervals and each diagnostic's own transition charges. We retain the primary family choices and resampling results when reporting these supplementary panels.
\begin{table}[htbp]
\centering\footnotesize
\caption{H1 policy comparisons on common execution intervals. Adaptive uses our primary H1 selector. Fixed uses $|e_b|>2c=0.2\%$; Vol uses $|e_b|>\max(2c,\sigma_b)$, where $\sigma_b$ is the sample standard deviation of the 511 completed returns in the last 512 closes. All rules use the same context eligibility, one-minute marks, actual transition charges and terminal liquidation. Net and active shares are percentages. We report every signal under each rule. Source: additional archived-stream diagnostic replay. Values rounded to $-100.00$ denote nearly complete losses; terminal wealth remains positive.}
\label{j:h1policycontrols}
\setlength{\tabcolsep}{3pt}
\begin{tabular}{@{}lrrrrrr@{}}
\toprule
& \multicolumn{3}{c}{Net (\%)} & \multicolumn{3}{c}{Active (\%)} \\
Signal & Adaptive & Fixed & Vol & Adaptive & Fixed & Vol \\
\midrule
Chronos & -10.11 & -100.00 & -88.17 & 0.04 & 45.72 & 1.66 \\
Chronos-2 & -48.09 & -100.00 & -94.89 & 0.10 & 21.76 & 2.15 \\
Moirai & -11.93 & -100.00 & -99.96 & 0.22 & 50.17 & 11.56 \\
TimesFM & -4.55 & -99.93 & -57.50 & 0.09 & 8.25 & 0.34 \\
TiRex & -16.52 & -99.46 & -13.81 & 0.17 & 8.45 & 0.37 \\
TOTO & -2.29 & -100.00 & -55.68 & 0.02 & 9.22 & 0.21 \\
TTM & -23.13 & -100.00 & -97.73 & 0.12 & 45.96 & 7.14 \\
Momentum & -38.60 & -100.00 & -100.00 & 0.09 & 57.23 & 18.16 \\
Reversal & -4.06 & -100.00 & -100.00 & 0.11 & 57.23 & 18.16 \\
Context mean & -62.99 & -99.97 & -99.97 & 2.26 & 96.88 & 93.11 \\
\bottomrule
\end{tabular}
\end{table}

\begin{table}[htbp]
\centering\footnotesize
\caption{Activation-matched long controls for annual and H1 accounts. We retain active rows and replace all nonzero directions with long exposure. We charge each path its own actual turnover and terminal exit at 0.1\% per unit. Net returns are cumulative percentages; TO counts exposure units. Source: additional archived-stream diagnostic replay.}
\label{j:activationlong}
\setlength{\tabcolsep}{4pt}
\begin{tabular}{@{}lrrrrr@{}}
\toprule
Family & Model Net & Long Net & Model TO & Long TO & Active rows \\
\midrule
\multicolumn{6}{l}{\textit{Annual configuration selection}} \\
Chronos & -12.88 & 1.74 & 14 & 14 & 8 \\
Chronos-2 & -47.03 & 6.14 & 148 & 146 & 147 \\
Moirai & -6.84 & -6.84 & 70 & 70 & 77 \\
TimesFM & -16.76 & -17.00 & 26 & 26 & 19 \\
TiRex & -7.42 & -7.42 & 44 & 44 & 42 \\
TOTO & -25.45 & 26.52 & 2 & 2 & 2 \\
TTM & -7.11 & 9.70 & 132 & 132 & 273 \\
\multicolumn{6}{l}{\textit{Common H1 policy}} \\
Chronos & -10.11 & -15.45 & 50 & 50 & 27 \\
Chronos-2 & -48.09 & 52.28 & 96 & 96 & 63 \\
Moirai & -11.93 & -11.93 & 124 & 124 & 145 \\
TimesFM & -4.55 & -8.99 & 84 & 84 & 60 \\
TiRex & -16.52 & -15.04 & 118 & 118 & 109 \\
TOTO & -2.29 & -0.51 & 16 & 16 & 13 \\
TTM & -23.13 & -6.90 & 80 & 80 & 80 \\
\bottomrule
\end{tabular}
\end{table}

\clearpage
\setcounter{table}{0}
\section{Conditional resampling records}
\label{j:resampling}

We report every reference H1 replay contrast in Table~\ref{j:replay}. We draw the same year-stratified circular blocks for each model and active diagnostic control, then reconstruct each $IR^*$ threshold account and flat decision. We charge buy-and-hold for entry and liquidation on each sampled path, resample calibration and main records separately, and apply the original cash-first and larger-band tie rules. We retain the same complete comparison set in every replicate.
{\footnotesize
\setlength{\tabcolsep}{4pt}
\begin{longtable}{@{}lrrrr@{}}
\caption{Common-H1 decision-layer replay against Buy-and-hold BTC and additional controls, with buy-and-hold contrasts first when available. Every replicate jointly resamples archived forecast edges and execution returns, including the calibration record, and recalculates threshold IR scores, abstention choices, positions, actual switching charges and terminal liquidation. Effects and simultaneous 95\% envelopes are annualized mean log-return percentage points; positive effects favor the model. The reference uses 168-row circular blocks, 799 replicates and maximum-statistic adjustment across all 28 contrasts. This conditions on archived edges and returns and does not regenerate forecasting models. Source: frozen-forecast decision-layer replay.}\label{j:replay}\\
\toprule
Family & Comparator & Effect & Simultaneous 95\% & $p_{adj}$ \\
\midrule
\endfirsthead
\toprule
Family & Comparator & Effect & Simultaneous 95\% & $p_{adj}$ \\
\midrule
\endhead
\bottomrule
\endfoot
Chronos & Buy-and-hold BTC & -32.41 & [-132.91, 68.10] & 0.98 \\
Chronos & Momentum & 5.09 & [-6.18, 16.36] & 0.89 \\
Chronos & Reversal & -0.87 & [-14.57, 12.83] & 1.00 \\
Chronos & Context mean & 11.85 & [-25.46, 49.15] & 0.99 \\
Chronos-2 & Buy-and-hold BTC & -39.74 & [-138.47, 59.00] & 0.94 \\
Chronos-2 & Momentum & -2.24 & [-16.41, 11.93] & 1.00 \\
Chronos-2 & Reversal & -8.20 & [-26.30, 9.90] & 0.88 \\
Chronos-2 & Context mean & 4.52 & [-30.02, 39.06] & 1.00 \\
Moirai & Buy-and-hold BTC & -32.68 & [-135.42, 70.07] & 0.99 \\
Moirai & Momentum & 4.82 & [-16.78, 26.41] & 1.00 \\
Moirai & Reversal & -1.14 & [-23.19, 20.91] & 1.00 \\
Moirai & Context mean & 11.57 & [-25.93, 49.08] & 0.99 \\
TimesFM & Buy-and-hold BTC & -31.60 & [-132.33, 69.12] & 0.99 \\
TimesFM & Momentum & 5.89 & [-9.06, 20.84] & 0.95 \\
TimesFM & Reversal & -0.07 & [-18.72, 18.58] & 1.00 \\
TimesFM & Context mean & 12.65 & [-22.89, 48.18] & 0.97 \\
TiRex & Buy-and-hold BTC & -33.39 & [-138.07, 71.29] & 0.99 \\
TiRex & Momentum & 4.10 & [-15.22, 23.43] & 1.00 \\
TiRex & Reversal & -1.86 & [-19.80, 16.09] & 1.00 \\
TiRex & Context mean & 10.86 & [-32.04, 53.76] & 1.00 \\
TOTO & Buy-and-hold BTC & -31.29 & [-131.11, 68.53] & 0.99 \\
TOTO & Momentum & 6.20 & [-3.72, 16.13] & 0.54 \\
TOTO & Reversal & 0.24 & [-13.95, 14.44] & 1.00 \\
TOTO & Context mean & 12.96 & [-24.25, 50.17] & 0.97 \\
TTM & Buy-and-hold BTC & -34.50 & [-135.08, 66.09] & 0.97 \\
TTM & Momentum & 3.00 & [-14.57, 20.57] & 1.00 \\
TTM & Reversal & -2.96 & [-23.72, 17.80] & 1.00 \\
TTM & Context mean & 9.76 & [-29.41, 48.92] & 1.00 \\
\end{longtable}
}

We compare buy-and-hold contrasts under 24-, 168- and 720-row blocks in Table~\ref{j:blocks}, using 799 reference replicates and 499 for each sensitivity. We separately report paired realized-return envelopes for the annual-selection paths in Table~\ref{j:inference}. We express contrasts in annualized log-return percentage points; their envelopes concern this measure, rather than cumulative returns or Sharpe ratios.
\begin{table}[htbp]
\centering\footnotesize
\caption{Block-length sensitivity of common-H1 model-minus-Buy-and-hold BTC decision-replay contrasts. Effects and simultaneous 95\% envelopes are annualized mean log-return percentage points. Each block specification adjusts over the complete 28-contrast model--control panel, although only Buy-and-hold BTC contrasts are displayed here. L=24: 499 replicates; L=168: 799 replicates; L=720: 499 replicates. Candidate threshold IR scores and abstention decisions, actual switching charges and terminal liquidation are recomputed within each replicate; archived forecasts remain fixed. Source: frozen-forecast decision-layer replay.}
\label{j:blocks}
\setlength{\tabcolsep}{4pt}
\begin{tabular}{@{}lrrrr@{}}
\toprule
Family & Effect & L=24 & L=168 & L=720 \\
\midrule
Chronos & -32.41 & [-133.48, 68.67] & [-132.91, 68.10] & [-124.78, 59.97] \\
Chronos-2 & -39.74 & [-138.93, 59.46] & [-138.47, 59.00] & [-128.65, 49.18] \\
Moirai & -32.68 & [-133.25, 67.89] & [-135.42, 70.07] & [-127.88, 62.52] \\
TimesFM & -31.60 & [-132.22, 69.01] & [-132.33, 69.12] & [-122.33, 59.12] \\
TiRex & -33.39 & [-133.82, 67.03] & [-138.07, 71.29] & [-128.50, 61.71] \\
TOTO & -31.29 & [-131.08, 68.50] & [-131.11, 68.53] & [-122.18, 59.59] \\
TTM & -34.50 & [-137.23, 68.24] & [-135.08, 66.09] & [-126.53, 57.54] \\
\bottomrule
\end{tabular}
\end{table}

{\footnotesize
\setlength{\tabcolsep}{4pt}
\begin{longtable}{@{}lrrrr@{}}
\caption{Paired annualized mean log-return contrasts against Buy-and-hold BTC and additional controls. Buy-and-hold is listed first within each family. Estimates and simultaneous 95\% intervals are annual log-return percentage points; positive values favor the model. The reference uses 168-row year-stratified circular blocks, 1,000 replicates, and maximum-statistic adjustment across all 28 contrasts. Inference conditions on the realized chronological policy paths. Source: frozen-forecast decision-layer replay.}\label{j:inference}\\
\toprule
Family & Comparator & Effect & Simultaneous 95\% & $p_{adj}$ \\
\midrule
\endfirsthead
\toprule
Family & Comparator & Effect & Simultaneous 95\% & $p_{adj}$ \\
\midrule
\endhead
\bottomrule
\endfoot
Chronos & Buy-and-hold BTC & -32.83 & [-104.19, 38.52] & 0.83 \\
Chronos & Momentum & 4.67 & [-7.03, 16.37] & 0.92 \\
Chronos & Reversal & -1.29 & [-7.37, 4.79] & 1.00 \\
Chronos & Context mean & 11.43 & [-14.27, 37.14] & 0.86 \\
Chronos-2 & Buy-and-hold BTC & -39.48 & [-111.50, 32.55] & 0.66 \\
Chronos-2 & Momentum & -1.97 & [-17.76, 13.81] & 1.00 \\
Chronos-2 & Reversal & -7.93 & [-19.41, 3.55] & 0.36 \\
Chronos-2 & Context mean & 4.79 & [-18.67, 28.24] & 1.00 \\
Moirai & Buy-and-hold BTC & -31.94 & [-103.23, 39.36] & 0.85 \\
Moirai & Momentum & 5.57 & [-6.81, 17.94] & 0.84 \\
Moirai & Reversal & -0.39 & [-9.40, 8.62] & 1.00 \\
Moirai & Context mean & 12.33 & [-13.62, 38.28] & 0.80 \\
TimesFM & Buy-and-hold BTC & -33.44 & [-103.27, 36.39] & 0.80 \\
TimesFM & Momentum & 4.06 & [-2.95, 11.08] & 0.60 \\
TimesFM & Reversal & -1.90 & [-13.66, 9.86] & 1.00 \\
TimesFM & Context mean & 10.82 & [-11.97, 33.61] & 0.80 \\
TiRex & Buy-and-hold BTC & -32.02 & [-102.22, 38.18] & 0.84 \\
TiRex & Momentum & 5.48 & [-4.44, 15.40] & 0.65 \\
TiRex & Reversal & -0.48 & [-13.55, 12.60] & 1.00 \\
TiRex & Context mean & 12.24 & [-11.11, 35.60] & 0.72 \\
TOTO & Buy-and-hold BTC & -34.91 & [-104.35, 34.52] & 0.75 \\
TOTO & Momentum & 2.59 & [-4.27, 9.46] & 0.94 \\
TOTO & Reversal & -3.37 & [-17.87, 11.13] & 1.00 \\
TOTO & Context mean & 9.35 & [-13.14, 31.84] & 0.90 \\
TTM & Buy-and-hold BTC & -31.98 & [-103.62, 39.67] & 0.85 \\
TTM & Momentum & 5.53 & [-7.33, 18.39] & 0.88 \\
TTM & Reversal & -0.43 & [-11.56, 10.70] & 1.00 \\
TTM & Context mean & 12.29 & [-13.36, 37.94] & 0.80 \\
\end{longtable}
}

We check positive finite account factors, common execution marks, actual transition charges and episode-to-account reconciliation. We perturb future and not-yet-completed returns to verify that earlier threshold and annual configuration choices remain unchanged, and include terminal unresolved drawdowns in the duration statistic. For the additional fixed-rule diagnostics, we also check causal volatility inputs and matched activation. These checks validate our accounting and information sets; independent validation of the underlying market observations remains a separate task.

\end{document}